\documentclass[onecolumn,authoryear]{els-mrw} 

\usepackage{amsmath,amssymb,amsfonts,amsthm,makeidx,graphicx}
\usepackage{txfonts}
\usepackage{helvet}
\usepackage{url}

\usepackage[utf8]{inputenc}
\usepackage[TS1,T1]{fontenc}
\usepackage{fourier,erewhon}
\usepackage{amssymb, amsbsy}
\usepackage{array, booktabs, longtable}
\usepackage{graphicx}
\usepackage{ragged2e}
\usepackage{subcaption}
\usepackage{comment}

\definecolor{garnet}{RGB}{84,1,21}

\newcommand{\mev}{MeV/$c$}

\newcommand{\PP}{${\rm I\!P}$}

\begin{document}

\chapter{Elastic and diffractive processes in DIS and hadron colliders}

\author[1,2]{Krista Smith}
\author[1,3]{Sanghoon Lim} 
\address[1]{\orgname{Pusan National University}, \orgdiv{Extreme Physics Institute}, \orgaddress{Busan, 46241, South Korea}}
\address[2]{\orgname{Inha University}, \orgdiv{Advanced Computer Science Research Institute}, \orgaddress{Incheon, 22212, South Korea}}
\address[3]{\orgname{Yonsei University}, \orgdiv{Department of Physics}, \orgaddress{Seoul, 03722, South Korea}}


\maketitle

\begin{glossary}[Glossary]
\term{Bjorken-x} The fraction of the target longitudinal momentum carried by the constituent, named after James Bjorken

\term{Diffractive process} 
An inelastic interaction involving particle production as a result of a photon-photon, photon-pomeron, or pomeron-pomeron interaction

\term{Dissociate} The target or projectile or both are shattered into a low mass system of particles as a result of a diffractive interaction 

\term{Elastic collision} An interaction between more than one particle in which particle production does not occur, and the incident particle does not lose energy as a result of the interaction

\term{Exclusive production} A measurement that excludes events in which the projectile or target dissociates

\term{Exotic hadrons} Particles that contain a different number of quarks than mesons or baryons, often referred to as $XYZ$ states, which can include tetraquarks (4 quarks), pentaquarks (5 quarks), hybrids (mixed states with gluon degrees of freedom), or glueballs 


\term{Hadron} 
Any particle that contains a quark and anti-quark pair (also called mesons, such as a pion) or three quarks (also called baryons, such as a proton)

\term{High energy} Physics that generally occurs at the energy scale above the rest mass of the proton, i.e. at 1 GeV/$c^2$ energy and above

\term{Inelastic collision}  An interaction between more than one particle in which particle production occurs, and the incident particle loses energy as a result of the interaction

\term{Nucleons}  Collectively refers to the protons and neutrons that make up an atomic nucleus 

\term{Partons}  Collectively refers to the quarks and gluons that make up protons and neutrons in an atomic nucleus

\term{Peripheral} In A$+$A collisions, an interaction between the target and projectile that takes place at a centrality of $\sim$ 60\% or larger


\term{Pomeron} Generally refers to a family of complex objects containing quarks and an even number of gluons; the most simple form is a two-gluon system

\term{Pseudorapidity} Also known as the boost variable in relativity, and is related to the rapidity for the case of particles with negligible mass compared to total energy

\term{Relativistic}  Commonly defined as an object traveling at speeds $\sim$ 60\% of the speed of light or greater

\term{Transverse momentum} The particle momentum in the plane perpendicular to the beam; if the $z$-axis is taken as the beam direction, the transverse momentum is the magnitude of the sum of squared momentum along the $x$ and $y$ axes 

\term{Ultra-peripheral} In A$+$A collisions, an interaction between the target and projectile that takes place at a distance more than twice the radius of the nuclei

\end{glossary}
\begin{glossary}[Nomenclature]
\begin{tabular}{@{}lp{34pc}@{}}
BNL &Brookhaven National Laboratory\\
CEBAF &Continuous Electron Beam Accelerator Facility \\
CERN &European Organization for Nuclear Research\\
DIS &Deep Inelastic Scattering\\
EIC &Electron-Ion Collider\\
FCC &Future Circular Collider\\
HERA &Hadron Electron Ring Accelerator \\
ISR &Intersecting Storage Rings\\
LHC &Large Hadron Collider\\
RHIC &Relativistic Heavy-Ion Collider\\
SLAC &Stanford Linear Accelerator\\
UPC &Ultra-Peripheral Collisions\\

\end{tabular}
\end{glossary}
\begin{abstract}[Abstract]
The strong nuclear force is one of the four fundamental forces in nature, but its existence was not discovered until well into the twentieth century.  The exploration of nuclear physics that began in the early twentieth century would not have been possible without the modern technology to both image the subatomic length scale and detect emissions of subatomic particles.  Unfortunately, these technologies were simply not available until recent times.  In contrast to other fields of physics, such as astronomy, physicists were unable to observe the behavior of subatomic particles as they were able to observe the stars and galaxies in the night sky.  Therefore, it follows that our understanding of the strong nuclear force is still growing and developing, and the need for continued exploration with advanced modern technologies is crucial.  In particular, measurements of elastic and diffractive processes in DIS and hadron colliders provide information on nucleons deep inside the nucleus that can help physicists gain a better understanding of the complexities of the strong nuclear interaction. 
\end{abstract}

\begin{BoxTypeA}[chap0:box1]{Key Points}\\
 $\bullet$ The strong nuclear force was not discovered until the development of particle detectors around the turn of the twentieth century.  Much of what scientists know today regarding nuclear physics has been discovered through data collected at particle accelerators. \\
   $\bullet$ Scattering measurements at the Stanford Linear Accelerator and Inner Storage Rings provided experimental evidence that the proton contains point-like structure and that the total cross section increases with increasing energy, respectively. \\
  $\bullet$ Diffractive processes have been studied at the Continuous Electron Beam Accelerator Facility, Hadron Electron Ring Accelerator, Relativistic Heavy-Ion Collider, and the Large Hadron Collider across a multitude of collision energies and beam species, and the experimental results are all consistent.\\
  $\bullet$  The upcoming Electron-Ion Collider and Future Circular Collider planned at Brookhaven National Laboratory and the European Organization for Nuclear Research are essential for further understanding of the strong nuclear force.
\end{BoxTypeA}
\section{Introduction}  
\label{sec:intro}


\begin{wrapfigure}{r}{0.0\linewidth}
  {
\includegraphics[width=0.25\linewidth]{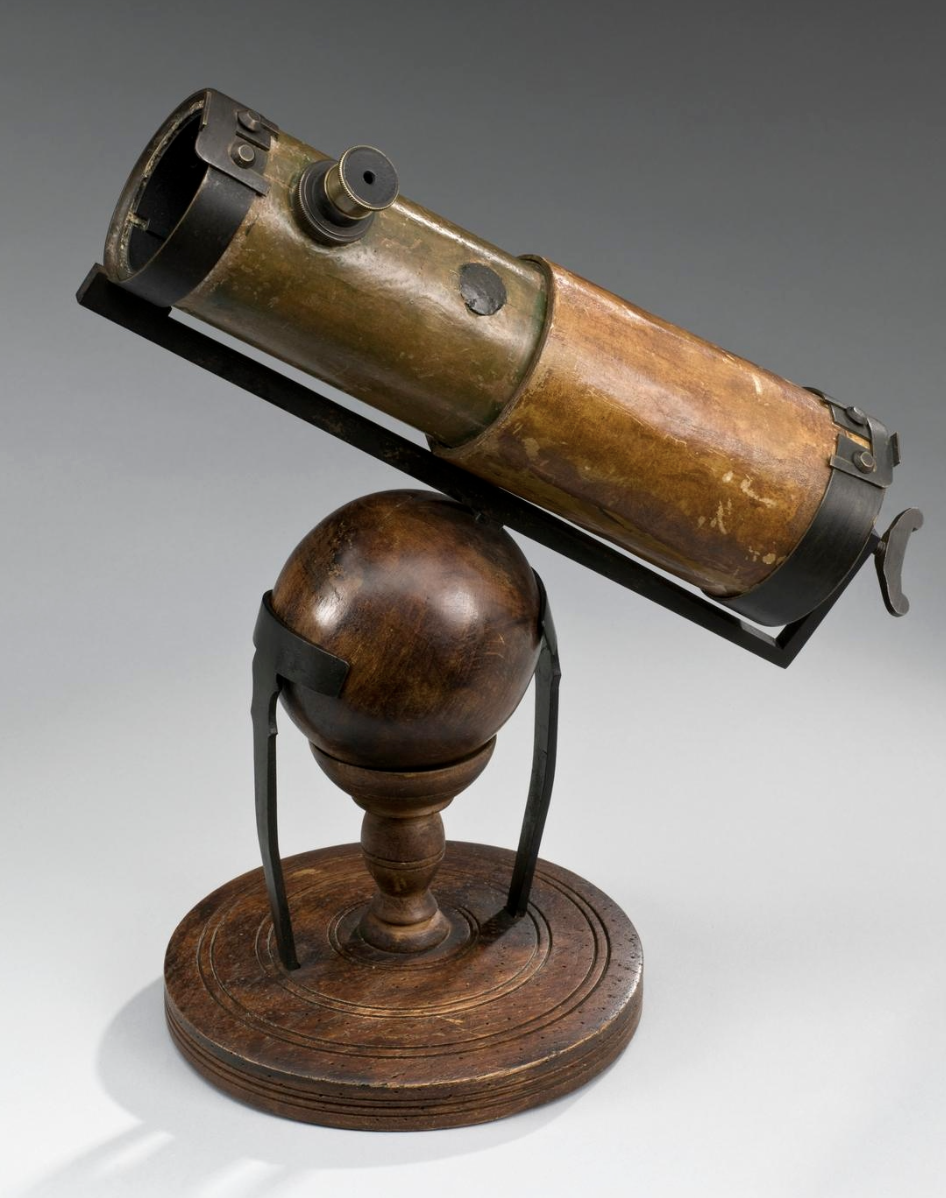}
}
\caption{A replica of Isaac Newton's reflecting telescope (1924).  Reprinted with permission from The Science Museum UK.}
\label{fig:newton}
  {
 \includegraphics[height=1.5\linewidth]{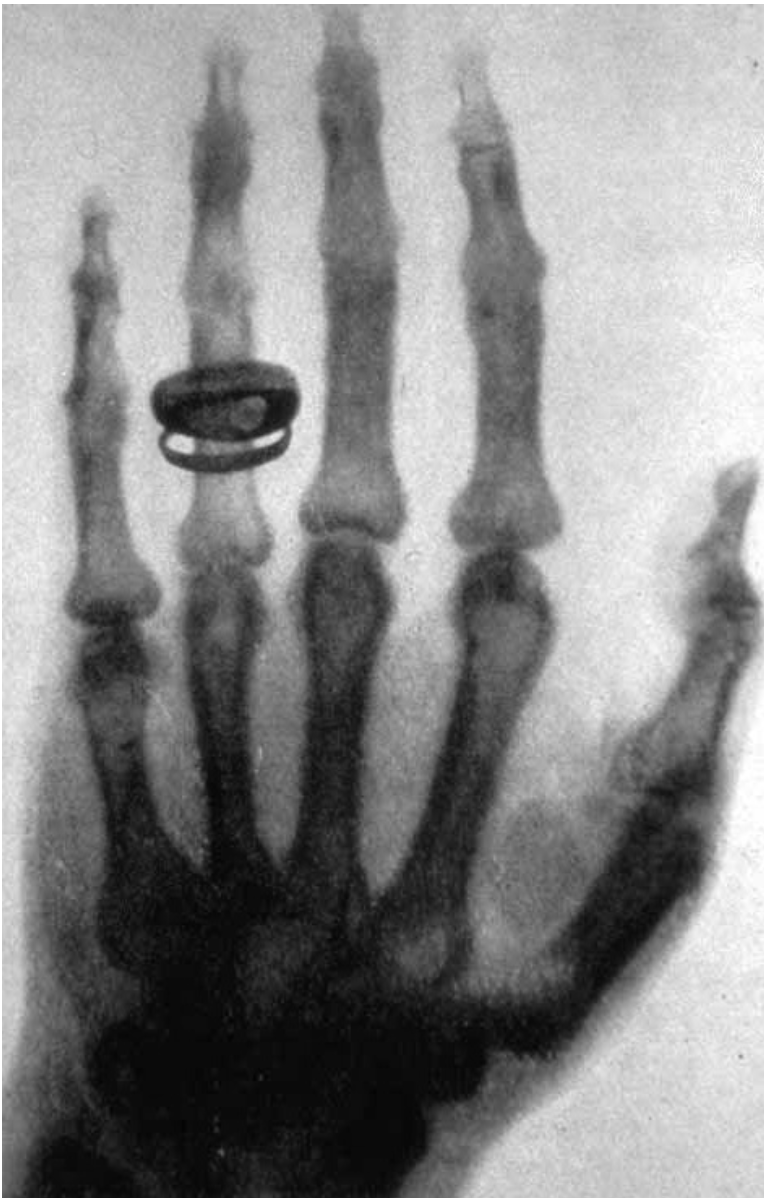}
}
\caption{An early image using x-rays (1896).  Reprinted with permission from World Scientific~(\cite{r1997r}). }
\label{fig:xray}
\end{wrapfigure}
\justifying
The study of elastic and diffractive processes in Deep Inelastic Scattering (DIS) and hadron colliders has historically taken place at high-energy particle accelerators.  Since the completion  in 1952 of the Cosmotron at Brookhaven National Laboratory, the world's first high-energy particle accelerator, physicists have been interested in collecting and analyzing data from elastic and diffractive processes in order to better understand the strong nuclear force. The four known fundamental forces of nature: the electromagnetic, weak, strong, and gravitational forces, have been studied by scientists since the early foundations of physics began in Ancient Greece, with understanding developing in parallel with geometry and other branches of mathematics, around 200 B.C. The availability of technology plays a vital role in the types of forces that physicists can adequately study at any given period of history. \\
\indent The physics principles first explored in Ancient Greece are predominately related to what we now consider Classical Mechanics.  If we could group the Earth, Milky Way galaxy, and Universe into three different scales, most commonly these three groupings are: subatomic, atomic, and macroscopic scales, which roughly correspond to length scales on the order of $10^{-19}$--$10^{-15}$ m, $10^{-12}$--$10^{-6}$ m, and greater than $10^{-6}$ m, respectively.  The largest length scale, the macroscopic scale, includes the scale at which we live daily life.  Classical mechanics provides a description of physics at this macroscopic scale.  This is to say that studying the fundamental forces as they behave in daily life requires the least dependence on technology in order to provide sophisticated imaging, considering we coexist at similar length scales.  One of the first reported physics principles was observed by Archimedes around 250 BC, describing the displacement of fluid by a submerged object.  Ancient Greece was a busy maritime environment, and Archimedes' Principle is regarded as the foundational principle in modern ship hydrostatics~(\cite{archimedes}).

An important technological development in terms of studying the behavior of a fundamental force at a distance was the telescope.  With the invention of the telescope by Hans Lippershey in 1608 using glass lenses, and the fine tuning of the telescope by Sir Isaac Newton in 1671 with reflecting lenses (see Figure~\ref{fig:newton}), the gravitational force could be studied at the cosmic scale.  Similarly, another powerful imaging technology was discovered with x-rays (see Figure~\ref{fig:xray}) by Wilhelm R$\ddot{\mathrm{o}}$ntgen in 1895.  Generally, the length scale that can be imaged is directly proportional to the length scale of the probe.  X-rays can provide imaging to the nanometer level, around $10^{-9}$ m, which is the approximate wavelength range for x-rays on the electromagnetic spectrum.  There were a myriad of technological advancements that took place all around the world between the times of Ancient Greece and the 19th century.  However, the development of the telescope to image the cosmic scale and the discovery of x-rays to image the atomic scale opened new doors for the study of the fundamental forces.

However, up until the year 1900, only two of the four fundamental forces were actually known: the electromagnetic force and the force of gravity.  It seems this is a direct consequence of physicists not having the proper technology to study the subatomic scale, as both the weak and strong forces are found within the nucleus of an atom. Therefore, the history of nuclear physics really begins in the twentieth century, where technological advancements had finally reached the ability to image to the subatomic scale.  
\clearpage
\section{Nuclear Physics in the Early Twentieth Century}
\label{sec:20thcent}
Physicists in the early twentieth century were exploring phenomena at the atomic scale.  By 1905, Albert Einstein had explained the photoelectric effect~(\cite{Einstein:1905cc}), a phenomenon discovered about 20 years earlier by Heinrich Hertz~(\cite{1887AnP...267..983H}), based on the quantization of light, nowadays commonly known as photons.  Max Planck had also used quantization in 1901 to explain the ultraviolet catastrophe~(\cite{Planck:1901oar}), introducing the Planck constant $h$.  There were also key developments made during the latter part of the nineteenth century that paved the way for the modern era of particle accelerators.  Not long after the discovery of the electron by JJ Thompson in 1897~(\cite{Thomson:1897cm}), the first generation of particle detectors was created. 

Ernest Rutherford developed the ionization chamber in 1899 to detect alpha particles in his experiments, and Hans Geiger developed what would later be known as the Geiger counter around this time.  The cloud chamber was also introduced by C.T.R. Wilson in 1911 to track a particle's trajectory, and Wilson received the Nobel Prize in 1927 for the invention.  The emergence of technology to detect subatomic particles was a critical aspect of the development of nuclear physics in the twentieth century.  In fact, the ability of Ernest Rutherford to detect the scattering of alpha particles was central to his 1911 discovery of the nucleus~(\cite{Rutherford:1911zz}). 

The field of physics was moving towards the study of smaller scales, propelled by the awarding of the Nobel Prize in 1919 to Max Planck and, in 1922, to Albert Einstein for their respective contributions around the turn of the century.  Rutherford had continued the series of alpha particle experiments at the famed Cavendish Laboratory at the University of Cambridge in England, and in 1919 discovered the proton~(\cite{FRS:1919nrm}).  Therefore, the model of today's atom that contains electrons, protons, and nuclei was not complete until 1919, or just over one hundred years ago at the time of writing.  

\begin{wrapfigure}{r}{0.0\linewidth}
  {
\includegraphics[width=0.56\linewidth]{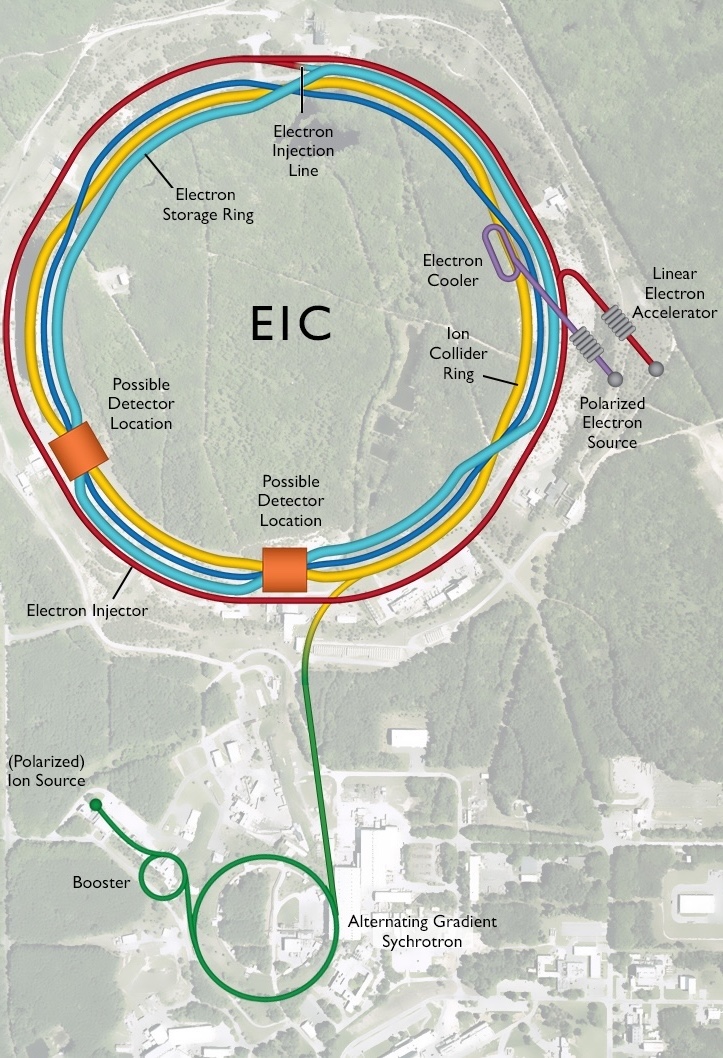}
}
\caption{The future Electron-Ion Collider at Brookhaven National Laboratory incorporates the Relativistic Heavy-Ion Collider acceleration chain.  Reprinted with permission from the U.S. Department of Energy.}
\label{fig:rhic_map}
\end{wrapfigure}

The development of quantum mechanics and quantum field theory came to the forefront of physics through the 1920s and 1930s, with Paul Dirac and Erwin Schrodinger receiving the Nobel Prize in 1933 for their contributions to quantum theory.  By this time in world history, the events leading up to World War II were beginning to unfold.  Nuclear physics took to the world stage with Italian physicist Enrico Fermi and the development of the first nuclear reactor in 1942 at the University of Chicago in the United States.  World War II came to an end in the year 1945.  Two years later, in 1947, the U.S. government announced it would build the first U.S. government-owned laboratory dedicated to the scientific study of atomic energy at Brookhaven National Laboratory.  The formation of CERN, the European Organization for Nuclear Research, was agreed upon by the founding member states shortly thereafter in 1949, and was also dedicated to the scientific study of atomic energy.
\section{Development of Particle Accelerators}
\label{sec:colliders}
The invention of the particle accelerator was undoubtedly a significant milestone in the study of high-energy nuclear physics.  
Ernest Lawrence, then a faculty member at the University of California, Berkeley, is credited with developing the first particle accelerator in 1929. Lawrence later received a patent for the design of the cyclotron in 1934 and was awarded the Nobel Prize in 1939 for the achievement. Both the DOE Lawrence Livermore National Laboratory and DOE Lawrence Berkeley National Laboratory are named in honor of Ernest Lawrence. It should be noted that Norwegian PhD student Rolf Wideroe at Aachen University in Germany designed the first known particle accelerator~(\cite{Wideroe:1927lju}). For more details regarding Wideroe's PhD work, please see the text by CERN senior accelerator physicist M. Vretenar~(\cite{Vretenar:2024yme}).
\clearpage
For nearly the past 100 years, scientists have been designing, building, and operating particle accelerators around the world. Currently, the highest energy particle accelerator is the Large Hadron Collider at CERN. A significant portion of the power is achieved from the use of the older generation collider, the Super Proton Synchrotron, where protons are initially accelerated to the maximum energy of 450 GeV. The most powerful accelerator in the United States in recent times was the Relativistic Heavy-Ion Collider at BNL, in operation until February 2026. A significant portion of the power of RHIC is achieved from the use of the older generation collider, the Alternating Gradient Synchrotron, where protons are initially accelerated up to the maximum energy of 24.3 GeV.  

The particle accelerator operations at LHC and RHIC are overseen by a special department and group of scientists responsible for steering and maintaining the beams. Both the LHC and RHIC are circular colliders, and contain two beams traveling in opposite directions that collide at the origin of the different experiments located around the ring. At RHIC, there are six locations in which the two beams intersect. Figure~\ref{fig:rhic_map} shows the beam progression through the acceleration chain and eventually into the RHIC tunnel. To briefly summarize the process at RHIC, the beams originate at the Electron Beam Ion Source~(\cite{Alessi:2010zz}). The beams then enter the Booster, where they are regrouped into bunches and accelerated to about 30\% the speed of light. Once the bunches reach the maximum energy in the Booster, they enter the Alternating Gradient Synchrotron for further acceleration and beam modulation~(\cite{Ozaki:2015saa}). For the heavy-ion beams, each bunch contains about 1 billion nuclei and is around 1 meter in length. From the AGS, the beams enter the RHIC tunnel one bunch at a time until all bunches are circulating in the RHIC tunnel, with around one hundred bunches for heavy-ion collisions~(\cite{Luo:2025qye}).  For more detailed information on collider physics and operations, please see the text by current BNL Collider Accelerator Department Chair W. Fisher~(\cite{Fischer:2013brf}).

\section{The Particle Zoo}
\label{sec:zoo}
By the time the Cosmotron, the first particle accelerator at Brookhaven National Laboratory, was operational in 1952, there were approximately one hundred particle accelerators already built and running around the world~(\cite{times_1952}).  Two years later, in 1954, the Bevatron at Berkeley had also been completed and was running.  Around this same time, a new approach was discovered to accelerate particles to even higher energies~(\cite{Brown:1988nr}), and BNL scientists proposed the Alternating Gradient Synchrotron.  The AGS was running at the maximum proposed energy of 33 GeV by 1960, and the second major particle accelerator at CERN, the Proton Synchrotron, had begun collecting data and reached its peak energy of 24 GeV in 1959.  Therefore, by 1960, at least four fully operational high-energy particle accelerators were operating with collision energies in the range $3-33$ GeV.  Tens of new particles were reported, initially believed to be fundamental particles, with physicists later referring to this period as \textit{The Particle Zoo}. 

\begin{figure}[t!]
\centering
    \includegraphics[width=0.8\textwidth]{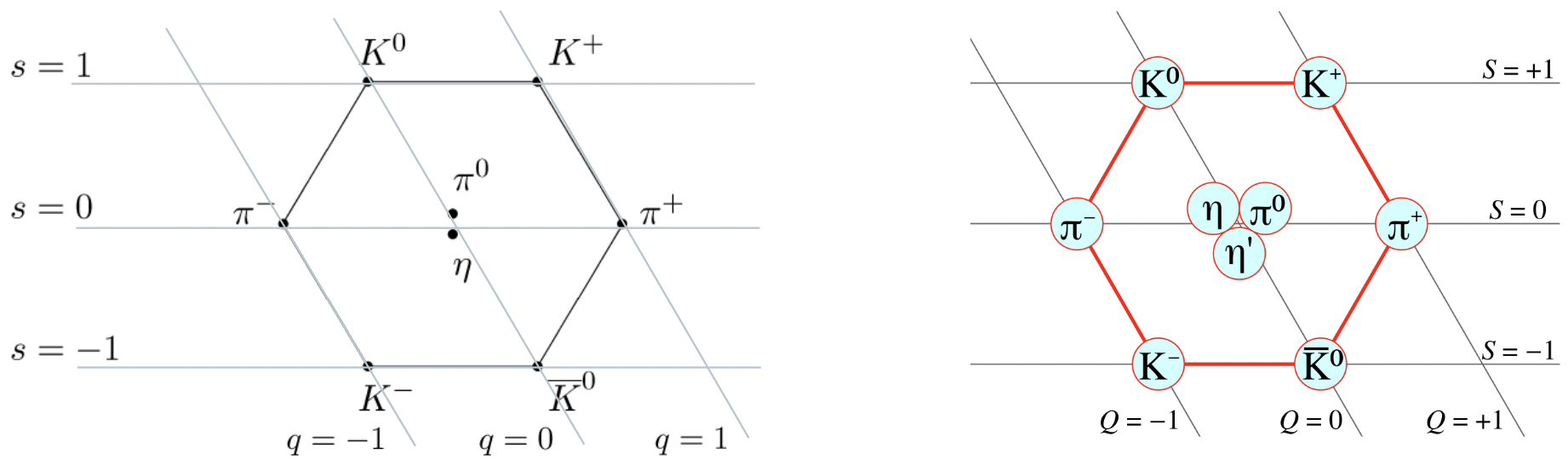}
  \caption{\label{fig:octet} Left:  The \textit{Eightfold Way} classification of spin 0 mesons into octets, proposed in 1962 by Murray Gell-Mann with Yuval Ne'eman~(\cite{Gell-Mann:1962yej}).  Right:  The revised \textit{Quark Model} classification into nonets, proposed in 1964 by Gell-Mann~(\cite{Gell-Mann:1964ewy}) and simultaneously by Zweig~(\cite{Zweig:1964ruk}).  The $\eta^{\prime}$ meson was added to complete the spin 0 nonet.  Reprinted with permission from Wikimedia Commons~(\cite{laura, nonet}).  
  }
\end{figure}

\begin{BoxTypeA}[chap1:box1]{The Quark Model (1964)}

The Quark Model, proposed simultaneously by Murray Gell-Mann~(\cite{Gell-Mann:1964ewy}) and George Zweig~(\cite{Zweig:1964ruk}) in 1964, is based on the premise that baryons and mesons are not fundamental particles, but are instead composite particles. In this way, all particles are either fundamental with no internal structure or are composed of some combination of quarks. More specifically, baryons and mesons are composed of valence quarks carrying quantum numbers that follow the Principle of Superposition~(\cite{griffiths_introduction_2018}). The classification of baryons into particles composed of three quarks ($q$) and mesons into particles composed of a quark and anti-quark ($\bar{q}$) pair can be generalized using the bra-ket notation~(\cite{griffiths_introduction_2018}) for a quantum mechanical state:
\begin{equation*}
    \big|~ \mathrm{Baryon}~ \big\rangle = \big| ~qqq~ \big\rangle \hspace{15mm}  \big|~ \mathrm{Meson~} \big\rangle = \big| ~q\bar{q}~ \big\rangle
\end{equation*}
The Quark Model was an extension of the \textit{Eightfold Way}, introduced by Gell-Mann with Yuval Ne'eman in 1962~(\cite{Gell-Mann:1962yej}). The Eightfold Way is a systematic method for grouping the zoo of particles discovered approximately during the years $1947-1962$ into octets based on shared characteristics. Figure~\ref{fig:octet} shows one such octet that groups pions, kaons, and $\eta$ mesons together, all spin-0 mesons, according to their strangeness number $s$ and electric charge $q$. Gell-Mann was later awarded the Nobel Prize in Physics in 1969 for his work.  Hadrons were grouped into baryons or mesons depending on the number of valence quarks. However, there also exists a category of exotic hadrons which do not fit into the groupings of baryons or mesons, such as tetraquarks. The quarks then carry quantum numbers, such as flavor (up, down, strange, charm, top, and bottom), electric charge, baryon number, spin, isopspin, and hypercharge. The Quark Model imposes constraints on certain combinations of quarks. For example, only hadrons that are color neutral are allowed. For more information on elementary particle theory and the Quark Model, please see the text by D. Griffiths~(\cite{Griffiths:2008zz}).  
\end{BoxTypeA}


\begin{minipage}[t]{0.35\textwidth}
    \includegraphics[width=1\linewidth]{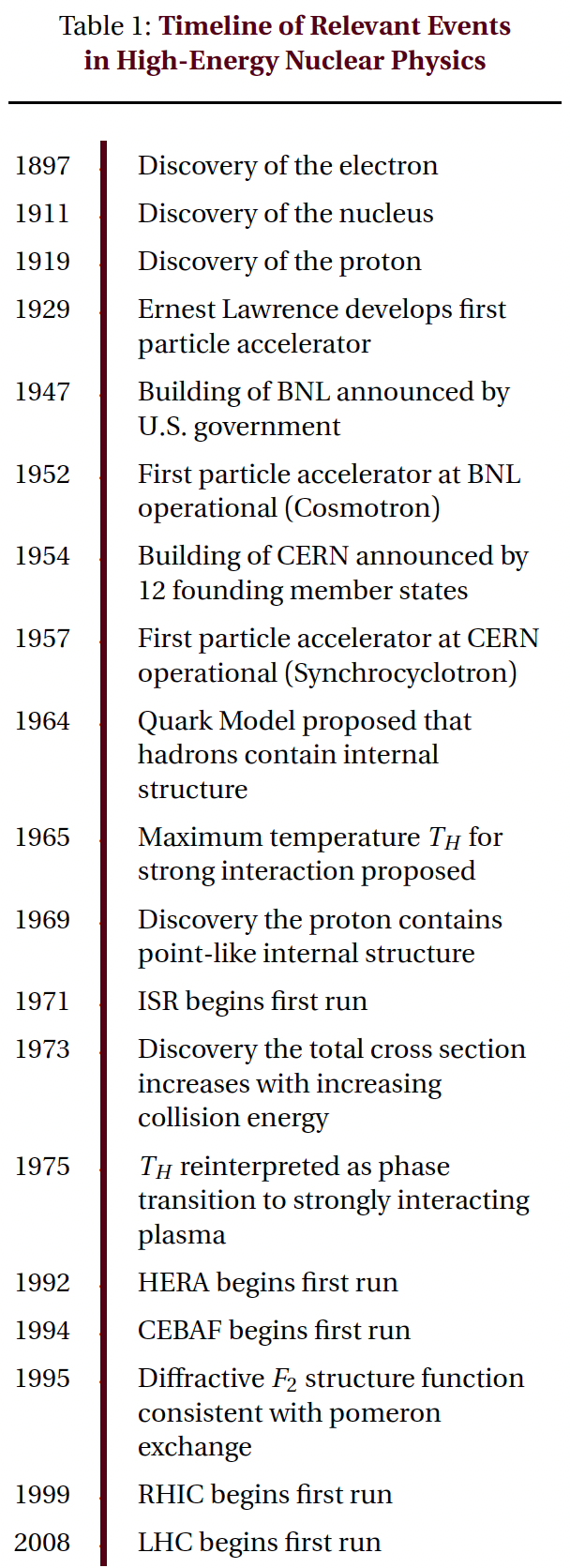}
\label{fig:timeline}
\end{minipage} \hfill
\begin{minipage}[t]{0.6\textwidth}
\vspace{-151mm}
\section{Brief Introduction to High-Energy Nuclear Physics}
\label{sec:hep}
High-energy physics generally describes physics at the energy scale of 1 GeV/$c^2$ and above. The general trend in high-energy physics has been to pursue higher and higher collision energies in particle colliders, based on the famed Mass-Energy Equivalence Principle~(\cite{Einstein:1905nhh}). The principle, proposed by Albert Einstein in the Special Theory of Relativity (1905), states that energy can be converted into mass and vice versa through the relation $E=mc^2$. This principle provides the fundamental argument for the experimental study of particle colliders: the higher the collision energy, the heavier the particles that can be produced. This reasoning is why the Large Hadron Collider received funding to build a collider with collision energies on the order of 1 TeV to search for the Higgs Boson. After the discovery of the Higgs boson in 2012~(\cite{ATLAS:2012yve,CMS:2012qbp}), it was determined to be the second heaviest particle ever discovered at $\sim125$ GeV/$c^2$, following the top quark at $\sim$172 GeV/$c^2$~(\cite{ParticleDataGroup:2024cfk}). 
\subsection{Timeline of Relevant Events}
\label{sec:timeline}
 The first particle collider credited with accelerating beams to over 1~GeV/$c^2$ was the Cosmotron, with proton beams at Brookhaven National Laboratory, which was fully operational in 1953. In addition to studying a wider range of particle production, higher collision energies also lead to hadron target and/or projectile shattering, enabling the study of hadron constituents. As will be discussed in more detail in Section~\ref{sec:elastic}, the Stanford Linear Accelerator discovered that the proton was not an elementary particle through deep-inelastic scattering experiments in the late 1960s~(\cite{Breidenbach:1969kd}). The electron beams used for these series of fixed-target experiments were accelerated to energies of $10-20$~GeV/$c^2$, essentially shattering the target protons upon impact. 
 
\hspace{5mm} A theory for the strong interaction was proposed less than five years later by David Gross and Frank Wilczek~(\cite{Gross:1973id}), which proposed that all proton constituents are bound within the hadron for sufficiently large values of the strong coupling $\alpha_s$. On the contrary, for sufficiently small values of the strong coupling, the constituents could become unbound in a phenomenon known as \textit{asymptotic freedom}. Several years later, preliminary work by Hagedorn~(\cite{Hagedorn:1965st}) who discovered a maximum temperature of the strong interaction $T_{H}$ was reinterpreted by Cabbibo and Parisi as a second-order phase transition to a state where hadron constituents are no longer confined~(\cite{Cabibbo:1975ig}).  
\end{minipage}

 \indent The field of high-energy nuclear physics became primarily focused on the discovery and characterization of Quark Gluon Plasma (QGP), a state of matter created in extremely hot and high-energy density environments, and measured via a handful of signatures at RHIC~(\cite{PHENIX:2004vcz, STAR:2005gfr, PHOBOS:2004zne, BRAHMS:2004adc}) and later at the LHC~(\cite{ALICE:2022wpn,ATLAS:2010isq,CMS:2010ifv,LHCb:2023png}). The minimum energy density believed to form QGP is $\sim 1~$GeV/fm$^3$~(\cite{PHENIX:2004vcz}). Particle beams at the Relativistic Heavy Ion Collider at Brookhaven National Laboratory, therefore, did not accelerate proton beams but instead accelerated Au nuclei, which contain 79 protons and 118 neutrons. Studies with heavier nuclei were also conducted at the Super Proton Synchrotron with the NA-50 experiment, for example~(\cite{NA50:1997hlx}). For a more detailed overview of relevant events in high-energy nuclear physics during the twentieth century, see the timeline in Table~1. Although the topic of this article involves diffractive physics, which is typically not associated with quark-gluon plasma formation, there are, however, diffractive processes that occur in A$+$A collisions. The next section~\ref{sec:centrality} will briefly introduce impact parameter and centrality for the discussion of diffraction in ultra-peripheral collisions in Section~\ref{sec:upcs}.   

\subsection{Common Experimental Observables}
\label{sec:centrality}
\begin{figure}
\centering
    \includegraphics[width=0.45\linewidth]{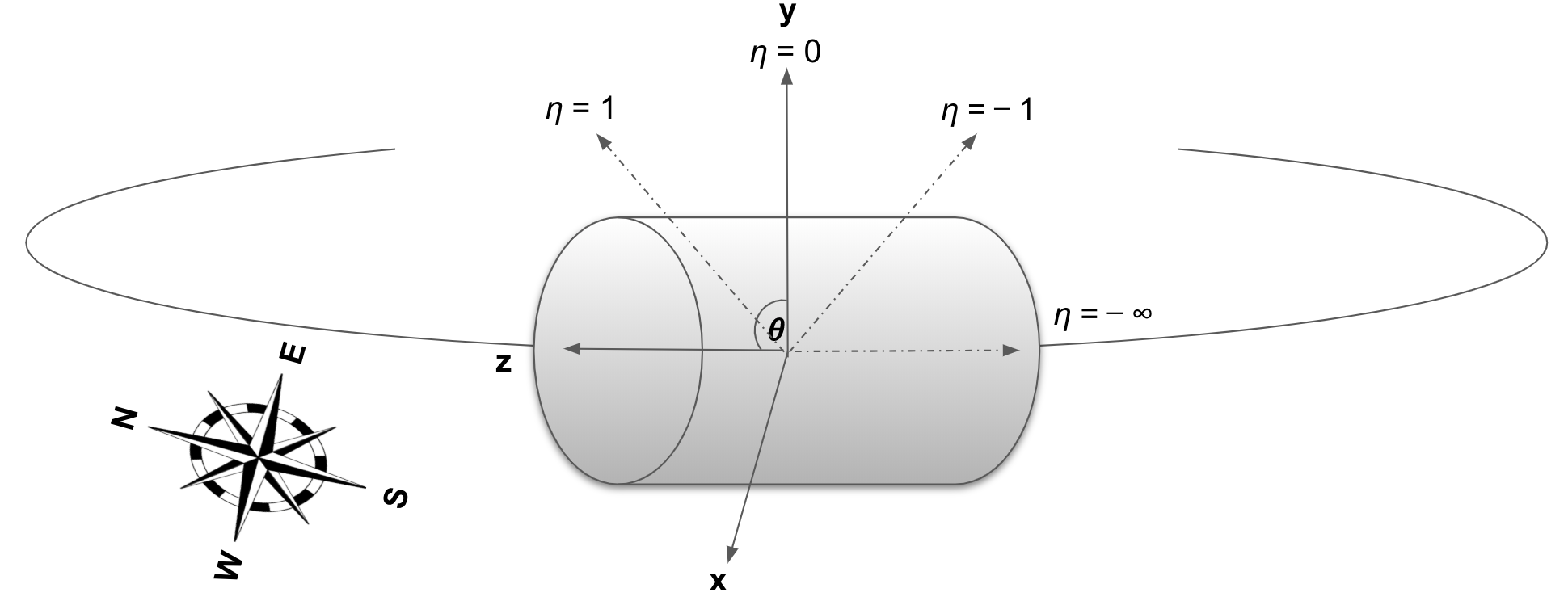}
    \captionof{figure}{A typical coordinate system in a particle collider experiment. The interaction point, the location where the two beams intersect, is at the origin of the coordinate system.  In this diagram, the positive x-axis is pointing radially outward, the positive y-axis is pointing upwards and the positive z-axis is clockwise along the beamline.  The pseudorapidity $\eta$ is defined in the yz-plane from $\infty$ to -$\infty$.  }
\label{fig:coord}
\end{figure}

A diagram of a typical coordinate system in a particle collider experiment is shown in Figure~\ref{fig:coord}. The interaction point, or the location where the two beams intersect, is at the origin of the coordinate system. 

\subsubsection{Time Scales}
One thing to note in high-energy physics experiments is that the particles are traveling at relativistic speeds. To briefly mention the time scales associated with an ultra-relativistic collision, the lifetime of the $J/\psi$ meson is approximately $10^{-21}$ seconds. A rough estimate of the time between the collision and the remnants reaching the detectors is about 10 nanoseconds, assuming $z=vt$, where $v=c$ and $z$ is the detector length. Therefore, the particle of interest, the $J/\psi$ meson, decays before it reaches the detector. The invariant mass of the $J/\psi$ meson is then reconstructed from the kinematic information of the daughter particles.    

\subsubsection{Conservation of 4-Momentum}
To reconstruct the invariant mass of the mother particle from the decay products, conservation of four-momentum is used.  Conservation of momentum can only apply to systems experiencing zero net force.  Although there is an external force present in the collision tunnel - the force of gravity - the time scales at which the collisions are taking place are too fast for gravity to exert any effect.  To reconstruct the invariant mass of the $J/\psi$ meson from the decay of dimuons, for example, the following formula is used:

\begin{center}
$q_1 = q_2 + q_3$  \\
$q_1^2 = (q_2 + q_3)^2$   
   
$= q_2^2 + 2q_2\cdot q_3 + q_3^2$  
     
$ = (q_2^0)^2-\bar{q}_2^2 + 2q_2 \cdot q_3 + (q_3^0)^2-\bar{q}_3^2 $
   
$ = E_2^2 + E_3^2 + 2(q_2^0q_3^0 - \bar{q_2}\cdot\bar{q_3}) - \bar{q}_2^2 - \bar{q}_3^2 $  
    
$ =  E_2^2 + E_3^2 + 2E_2E_3 - 2\bar{q_2}\cdot\bar{q_3} - \bar{q}_2^2 - \bar{q}_3^2 $  
    
$ = (E_2^2 - \bar{q}_2^2) + (E_3^2 - \bar{q}_3^2) + 2E_2E_3 - 2\bar{q}_2\cdot \bar{q}_3 $
   
$= m_{\mu}^2 + m_{\mu}^2 + 2E_2E_3 - 2\bar{p}_2\cdot \bar{p}_3$ 
    
$ = (m_{\mu\mu}^{J/\psi})^2 $ 
\end{center}

Here, the mass of the muon is assigned rather than measured, since the probability of high $p_T$ pions or other particles traveling the full length of the detector to the muon identifier is rather low.  The three momentum $\vec{p}$ is measured using the curvature of the magnetic field, such that:

\begin{center}
    $|\vec{F}_{L} = |\vec{F}_c|$

    $q|\vec{v}||\vec{B}| = \frac{mv^2}{R}$

    $|\vec{p}| = q|\vec{B}|R$
\end{center}

 One of the main observables in high-energy nuclear physics is the particle transverse momentum $p_T$, which is the magnitude of the momentum in the x-y plane, transverse to the direction of the beam.  Transverse momentum values can range from upwards of 100 GeV/$c$ in experiments such as ATLAS~(\cite{ATLAS:2008xda}) down to 0 GeV/$c$ in experiments such as STAR~(\cite{STAR:2002eio}).

\subsubsection{Rapidity}
 Another common observable is the rapidity $y$ of the particle.  Rapidity is also known in relativity as the boost variable.  It is closely related the the pseudorapidity $\eta$, as seen by comparing the two definitions below~(\cite{intro_faya}), where $\beta=v/c$:     

\begin{center}
  \vspace{-5mm}
    \begin{equation*}
    y = \mathrm{tanh^{-1}}\beta_z = \frac{1}{2}\mathrm{ln}\left ( \frac{1+\beta_z}{1-\beta_z}\right ) = \frac{1}{2}\mathrm{ln}\left ( \frac{E+p_z}{E-p_z}\right )
    \end{equation*}
  \end{center}

\begin{center}
  \vspace{-5mm}
    \begin{equation*}
    \eta = \frac{1}{2}\mathrm{ln}\left ( \frac{|\bar{p}|+ p_z}{|\bar{p}|- p_z}\right ) 
    \end{equation*}
  \end{center}

\begin{wrapfigure}{r}{0.0\linewidth}
  {
\includegraphics[width=0.37\linewidth]{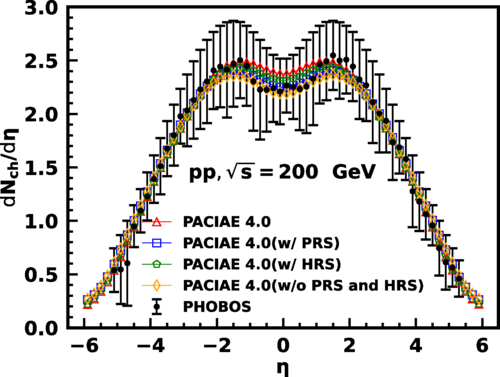}
}
\caption{The distribution of charged particle density $dN_{ch}/d\eta$ as measured by the PHOBOS experiment~(\cite{PHOBOS:2010eyu}) is shown in $p+p$ collisions at $\sqrt{s}=200$~GeV and compared to simulations. Reprinted with permission from the American Physical Society~(\cite{Xie:2025vnh}).}
\label{fig:dnch}
\vspace{5mm}
  {
 \includegraphics[width=1.00\linewidth]{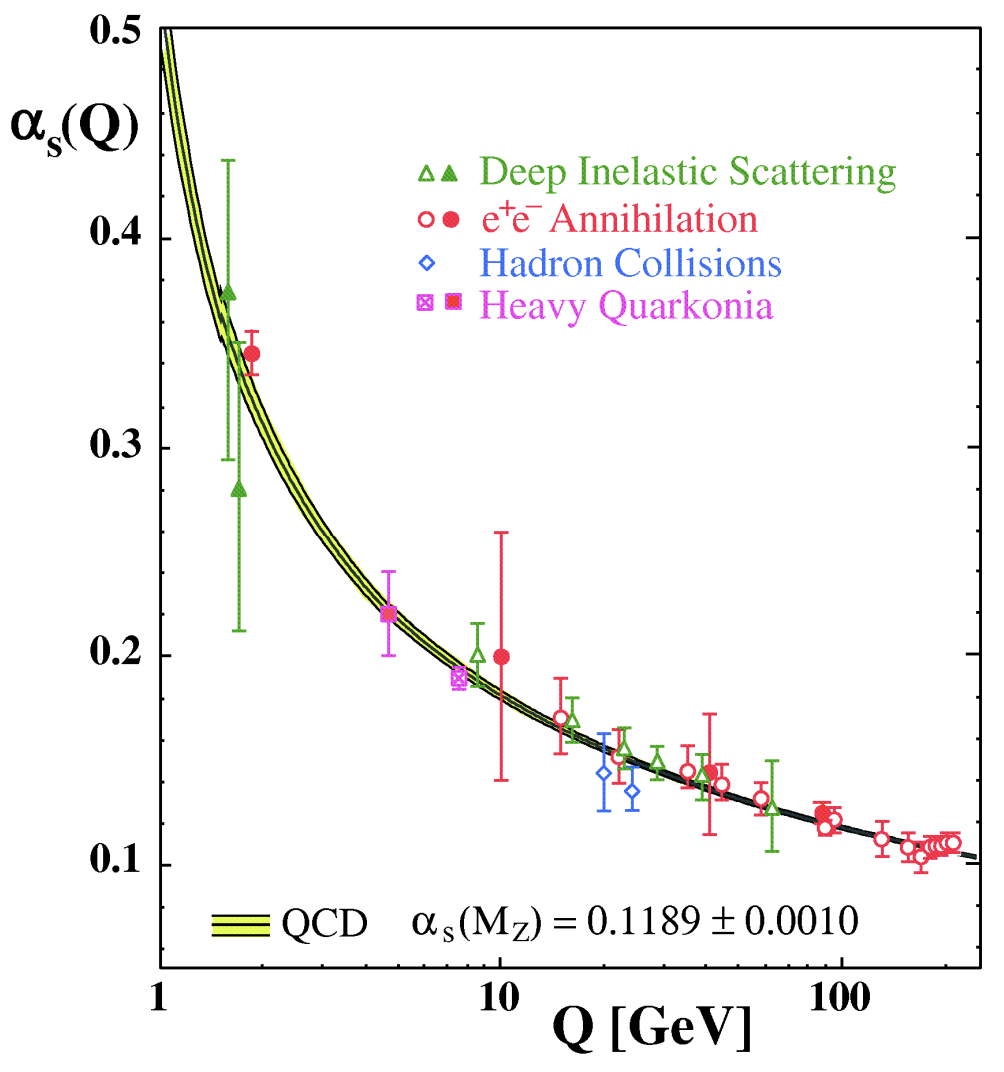}
}
\caption{The strong coupling $\alpha_s$ shown as a function of momentum transfer $Q$ for a variety of different experiments.  Please see the text for the complete list of sources.  Reprinted with permission from Elsevier~(\cite{Bethke:2006ac}).}
\label{fig:alphas}
\end{wrapfigure}

The primary difference is the mass of the particle in question.  If the rest mass of the particle is much smaller than the particle's kinetic energy (m$c^2$ << E), then the appropriate quantity to use is the pseudorapidity.  Similarly, if the rest mass of the particle is no longer negligible, such as for the D$^0$ or $J/\psi$ meson, then the rapidity is the more appropriate quantity.  Looking again at Figure~\ref{fig:coord}, three different pseudorapidity regions can be seen: $\eta>0$, $\eta=0$, and $\eta < 0$.  These regions correspond to forward, mid, and backward rapidity, respectively.  In collisions with identical beams, the forward and backward pseudorapidity measurements are expected to produce the same result.  However, in asymmetric collisions, like $p$$+$A collisions, the results at forward and backward rapidity are not expected to be identical.  In general, it is also expected that forward, mid, and backward rapidity results provide different information regarding the collision.  For example, in symmetric collisions there is a larger number of particles produced at mid-rapidity ($\eta\sim0$) than at forward or backward rapidity~(\cite{Xie:2025vnh, PHOBOS:2010eyu}), as shown for $p+p$ collisions at $\sqrt{s}=200$~GeV in Figure~\ref{fig:dnch}.

\subsubsection{Momentum Transfer}
\label{sec:momentum}
As described in Section~\ref{sec:colliders}, particle colliders consist of two beams of particles traveling in opposite directions.  The particles can be photons, electrons, heavy nuclei, or other particles, most commonly proton beams.  For the case of hadron colliders, the squared momentum transfer $Q^2$ denotes the momentum imparted to a parton in the target nucleon from a parton in the projectile nucleon.  A squared momentum transfer above $Q^{2} >$ (1 GeV)$^2$ is generally considered large.  The majority of interactions in high-energy collisions involve large momentum transfer.  A process involving large momentum transfer is considered to fall within the hard QCD scale and is therefore perturbative.  

As shown in Figure~\ref{fig:alphas}, the strength of the strong coupling $\alpha_s$ depends on the momentum transfer $Q$.  As the momentum transfer increases, the strength of the strong coupling weakens, as shown by the falling trend in the data.  This falling trend indicates that $\alpha_s$ becomes sufficiently small at high momentum transfer, allowing perturbative QCD to accurately describe the processes.  Perturbative QCD has been a very successful theory~(\cite{Gross:1998jx}), but it cannot describe the full momentum spectrum available to the processes governed by the strong interaction.  Figure~\ref{fig:alphas} includes work from the following sources~(\cite{Bethke:2000ai, Glasman:2005ik, Davier:2005xq, Mason:2005zx, Blumlein:2002qeu, Ellis:1994py, Kim:1998kia, Kataev:2001kk, Santiago:2001mh, Bethke:2002rv, Penin:1998zh, Albino:2002ck, CLEO:1997eca, MovillaFernandez:2002ce, Haidt1995, TOPAZ:1993vyh, UA1:1995tjy, UA6:1999owq, CDF:2001myd, ALEPH:2005ab}). 

\subsubsection{Collision Centrality}
\label{sec:centrality}
\begin{figure}[t!]
  \begin{subfigure}[b]{0.4\textwidth}
    \includegraphics[width=\textwidth]{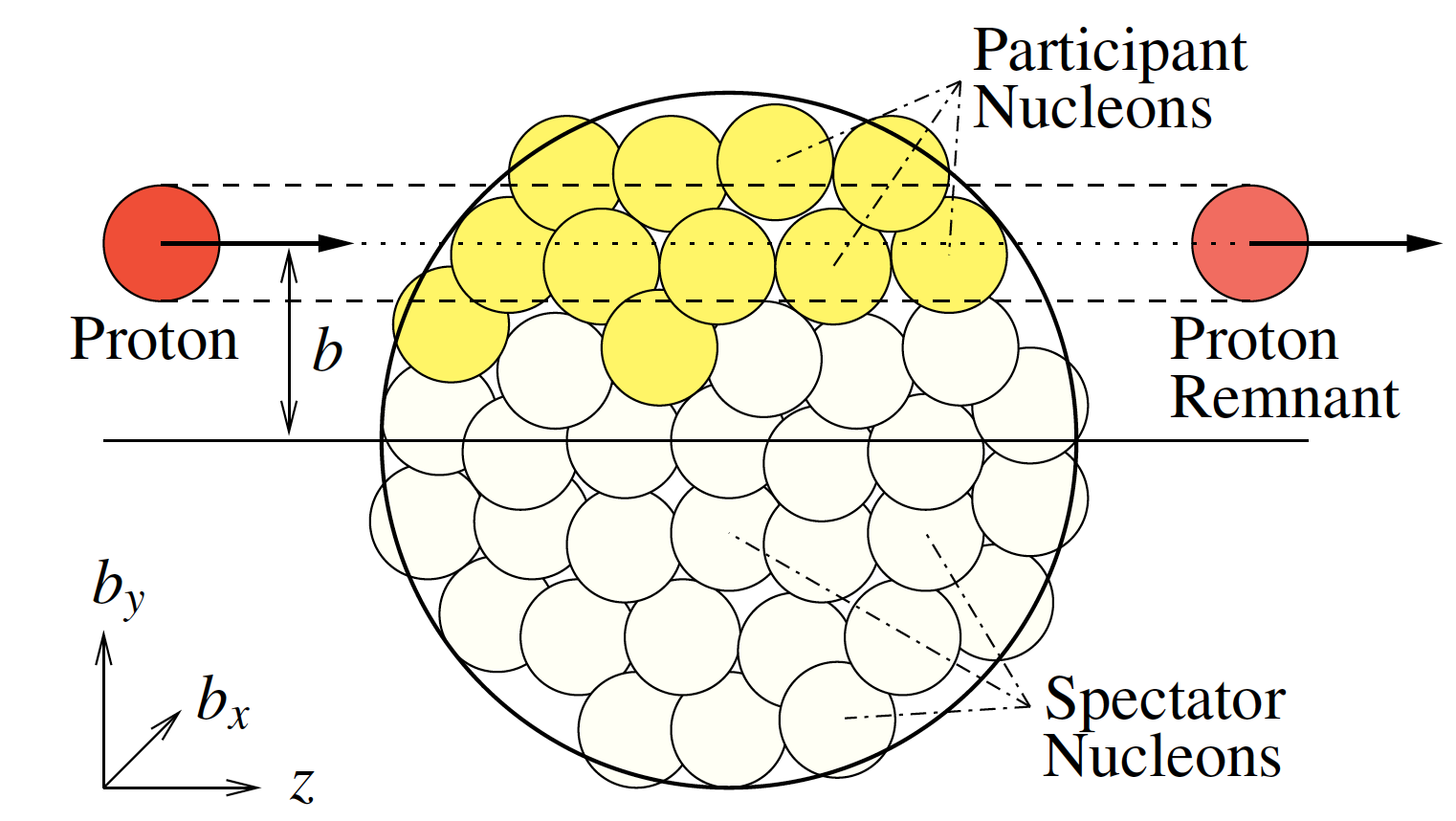}
  \end{subfigure}
 \hfill
  \begin{subfigure}[b]{0.5\textwidth}
    \includegraphics[width=\textwidth]{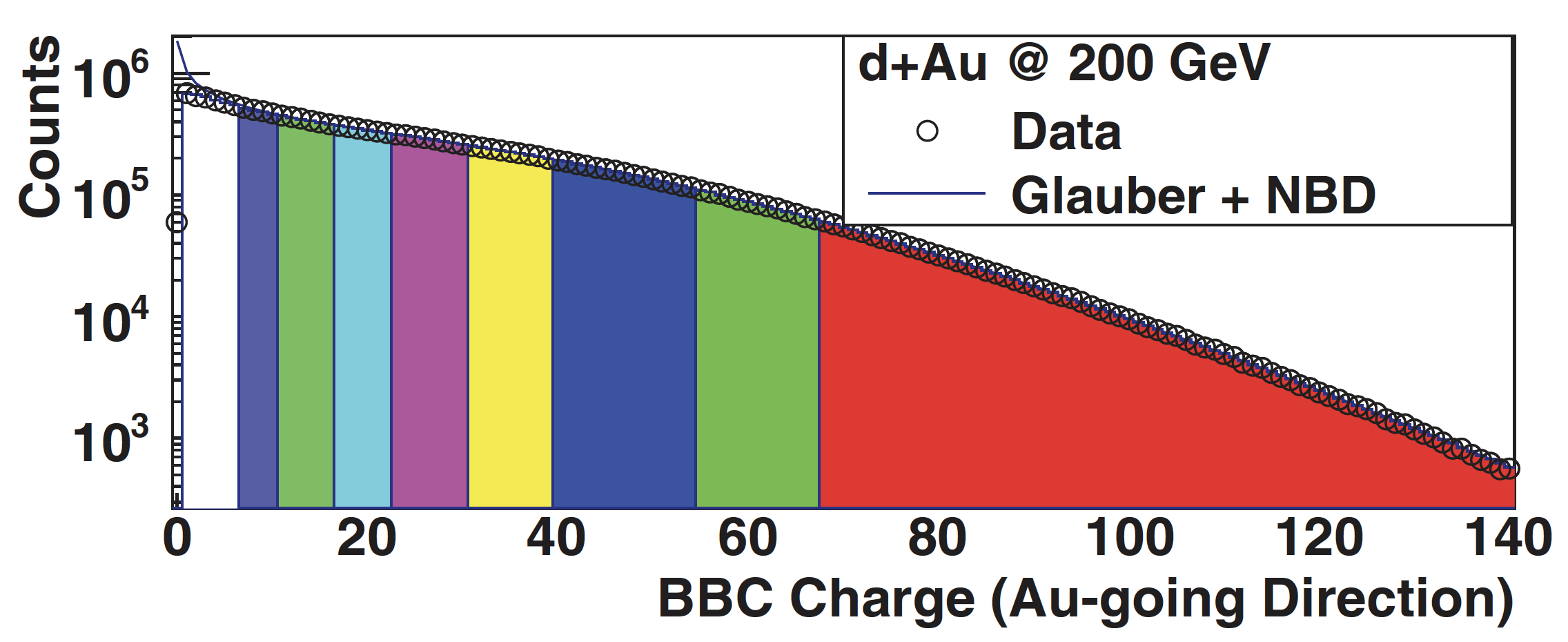}
     \end{subfigure}
  \caption{\label{fig:bbc_charge} Left:  Diagram depicting a $p$$+$A collision.  The projectile proton $p$ is offset from a head-on collision with the nucleus A by the impact parameter $b$.  The shaded (unshaded) constituents represent participant (spectator) nucleons.  
  Image Credit: M. Bruinsma, Ph.D. Thesis (Utrecht University)~(\cite{Bruinsma:2002iz}).  Right:  The simulated charge distribution in 2008 $d+$Au collisions at $\sqrt{s_{_{NN}}}$ = 200 GeV by the PHENIX experiment.  The open black circles are the measured data points and the multi-colored bands represent the centrality classes.  Reprinted with permission from the American Physical Society~(\cite{PHENIX:2013mpn}).}
\end{figure}

In collisions with heavy nuclei, the radius of the nuclei is $\sim$7 fm, while the radius of a proton is $\sim 0.8$ fm. The larger radius of heavy nuclei introduces an impact parameter $b$ that is negligible in $p+p$ collisions, as shown on the left in Figure~\ref{fig:bbc_charge}. The impact parameter cannot be reliably measured in high-energy nuclear experiments, and so an alternative approach was introduced involving \text{centrality}. Centrality is the partitioning of measured charged particles into percentage classes of the total number of non-diffractive inelastic events. Simulation studies using the Glauber model~(\cite{Wang:1991hta}) can help determine the number of charged particles in a given centrality class.  

In Figure~\ref{fig:bbc_charge}, the diagram on the right shows a simulated charge distribution in 2008 $d+$Au collisions at $\sqrt{s_{_{NN}}}$ = 200 GeV by the PHENIX experiment~(\cite{PHENIX:2013mpn}).  The open black circles are the measured data points, and the multi-colored bands represent the centrality classes. For example, the red column represents the most central collisions where the largest number of charged particles are produced, corresponding to the $0-5$\% centrality class. The white column represents the most peripheral collisions where the fewest number of charged particles are produced, corresponding to the $70-88$\% centrality class. It follows that heavy-ion collisions are classified into central and peripheral events. As with rapidity, measurements in high-energy nuclear physics depend significantly on the collision centrality.  Although diffractive interactions occur in all centrality classes of heavy-ion collisions, measurements of diffractive physics have been successfully extracted only for peripheral and ultra-peripheral collisions as of the time of writing.
\clearpage 

\subsection{Ultra-Peripheral Collisions}
\label{sec:upcs}
An ultra-peripheral collision describes the diffractive interaction between two passing nuclei in a heavy-ion (A$+$A) collision. The interaction takes place when the impact parameter $b$ between the passing nuclei is more than twice the radius $r$ of the nucleus, such that $b > 2r$~(\cite{ALICE:2021gpt}). This type of interaction typically does not produce a large number of charged particles. Referring back to Figure~\ref{fig:bbc_charge}, we recall that the $x$-axis denotes the number of charged particles. The centrality class for the most peripheral collisions is nearest the origin, and therefore has the fewest number of charged particles produced.  

It follows that ultra-peripheral collisions would produce even fewer charged particles, and this is indeed the case. The signature for an ultra-peripheral collision in a two-body decay, for example, is events with exactly two tracks in the detector~(\cite{ALICE:2019tqa, ALICE:2023kgv}). As will be discussed in more detail in Section~\ref{sec:diffractive}, there are several different types of diffractive interactions possible in inelastic scattering. Note that not all diffractive interactions are possible in every collision system. In heavy-ion collisions, however, such as $p$$+$A or A$+$A collisions, all known diffractive interactions can potentially occur.

\begin{wrapfigure}{r}{0.0\linewidth}
  {
 \includegraphics[width=0.45\linewidth]{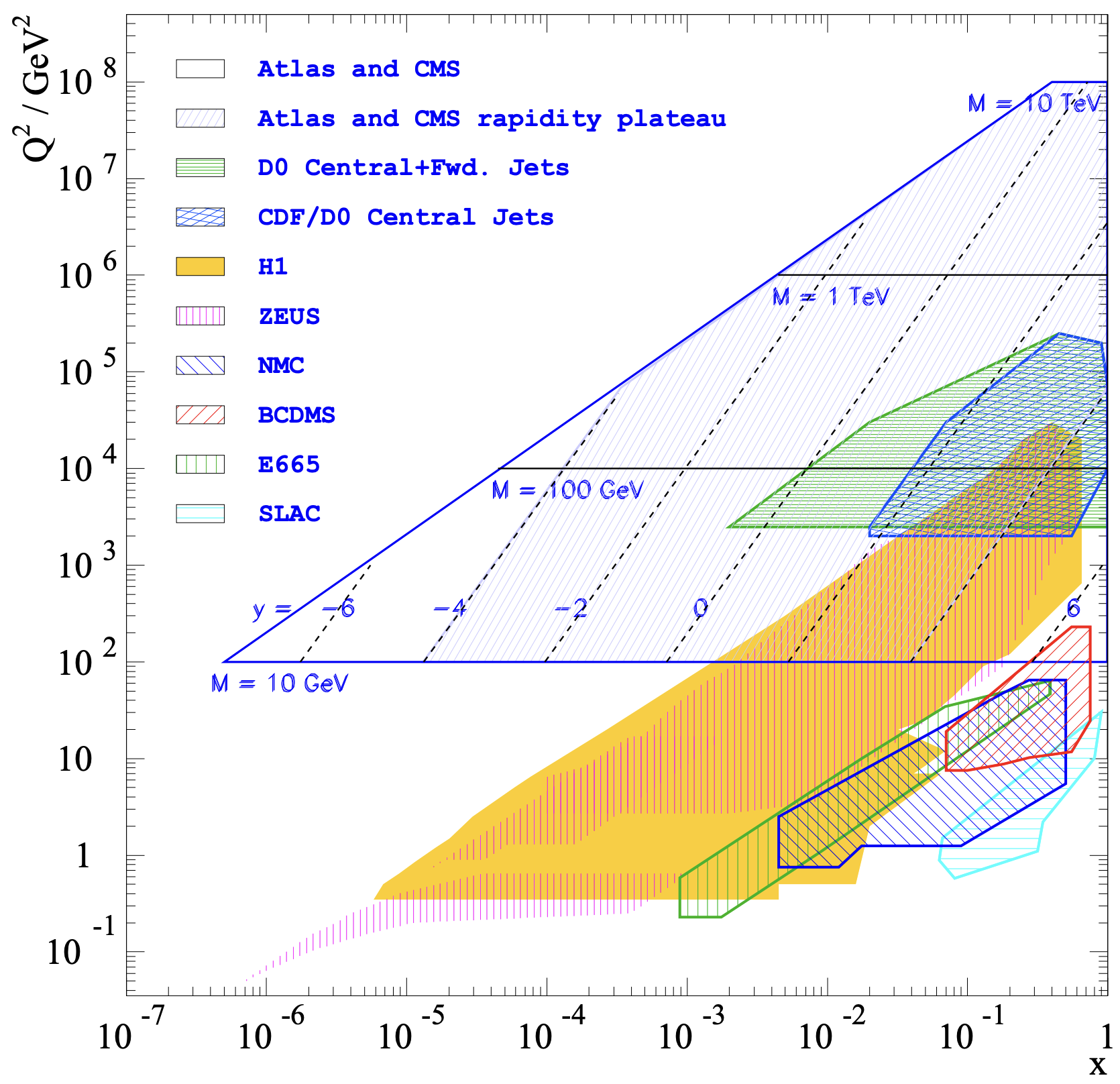}
}
\caption{Diagram of the $Q^2$ versus Bjorken-$x$ region covered for a selection of fixed target and particle collider experiments.  Reprinted with permission from the European Physical Journal C~\cite{South:2016cmx}. }
\label{fig:Q2_summary}
\end{wrapfigure}

\subsection{Bjorken Scaling}
\label{sec:lowx}
James Bjorken was a theoretical physicist at the Stanford Linear Accelerator during the late 1960s, when SLAC was conducting a series of deep-inelastic scattering experiments of the proton.  The Quark Model had been proposed in 1964 by Murray Gell-Mann and George Zweig, as discussed in Section~\ref{sec:zoo}.  In 1968, James Bjorken proposed the dimensionless Bjorken scaling quantity $x$ for deep inelastic scattering:

\begin{equation*}
    x = \frac{Q^2}{2p_{2}\cdot q},
\end{equation*}

where $Q^2$ is the squared momentum transfer, $p_{2}$ is the incoming four momentum of the target, $q$ is the four momentum of the exchanged virtual photon, and $p_{2}\cdot q$ is the scalar product~(\cite{modern_physics}).  Bjorken predicted that the proton inelastic cross section would be more or less independent of $Q^2$, and that this behavior would be expected if the proton contained point-like internal structure.  The following year, results published from SLAC showed conclusive evidence that the proton inelastic cross section was independent of $Q^2$, in stark contrast to the proton elastic cross section measurements~(\cite{Breidenbach:1969kd}), which will be discussed in more detail in Section~\ref{sec:elastic}.  
For a complete description of the kinematics of inelastic scattering, see the text by M. Peskin \& D. Schroeder~(\cite{Peskin:1995ev}).

The Bjorken scaling variable $x$, commonly known as Bjorken-$x$ or simply $x$, represents the fraction of the target longitudinal momentum carried by
the constituent, with values ranging between $0-1$.  The $Q^2$ vs $x$ phase space of an experiment is a defining characteristic of the type of physics the experiment can study, as shown in Figure~\ref{fig:Q2_summary}.  Perturbative Quantum Chromodynamics is very successful in describing the physics of hard processes, which occur at large $Q^2$.  The correlation of $Q^2$ with Bjorken-$x$ as seen in the figure implies that large $Q^2$ corresponds to large Bjorken-$x$, while small $Q^2$ corresponds to small Bjorken-$x$.

\begin{figure}
\centering
    \includegraphics[width=0.65\linewidth]{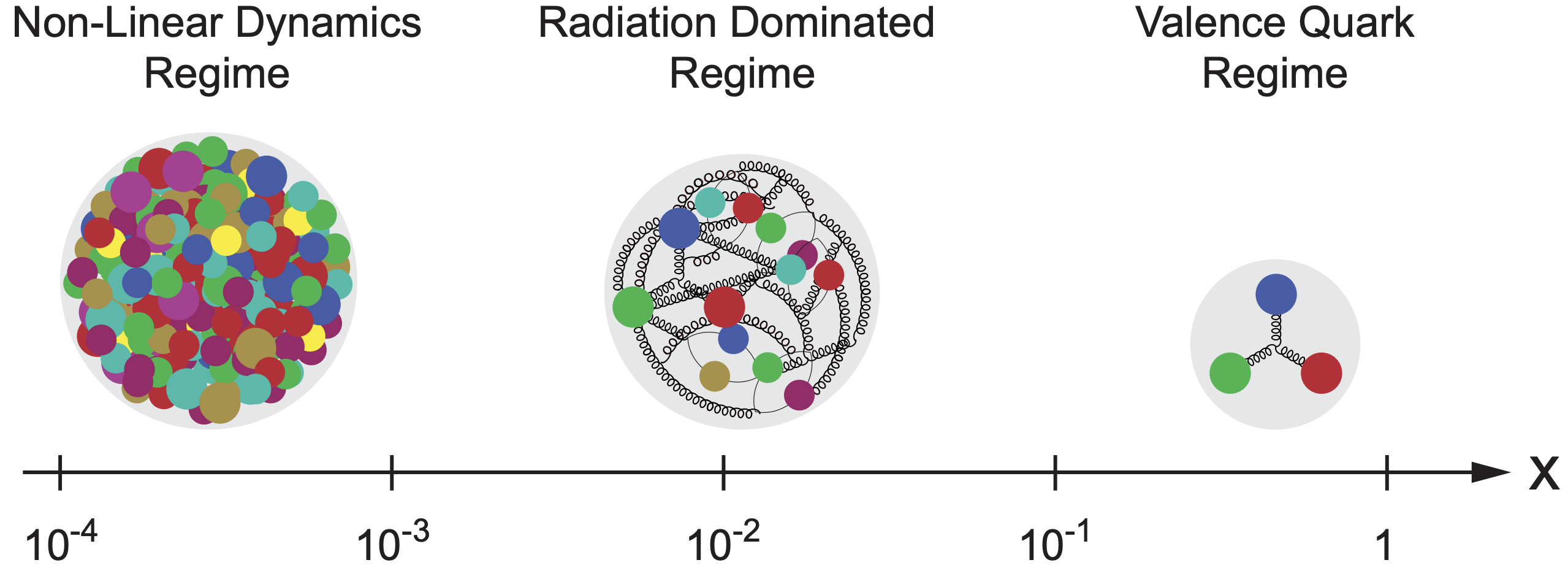}
    \captionof{figure}{The proton is imagined at three different Bjorken-$x$ scales.  The largest scale on the right corresponds to an approximate internal structure of three valence quarks, while the smallest scale on the left corresponds to an approximately continuous sea of partons.  Reprinted with permission from IOP Publishing~(\cite{Aschenauer:2017jsk}).}
\label{fig:x_scale}
\end{figure}
\begin{wrapfigure}{r}{0.0\linewidth}
  {
\includegraphics[width=0.45\linewidth]{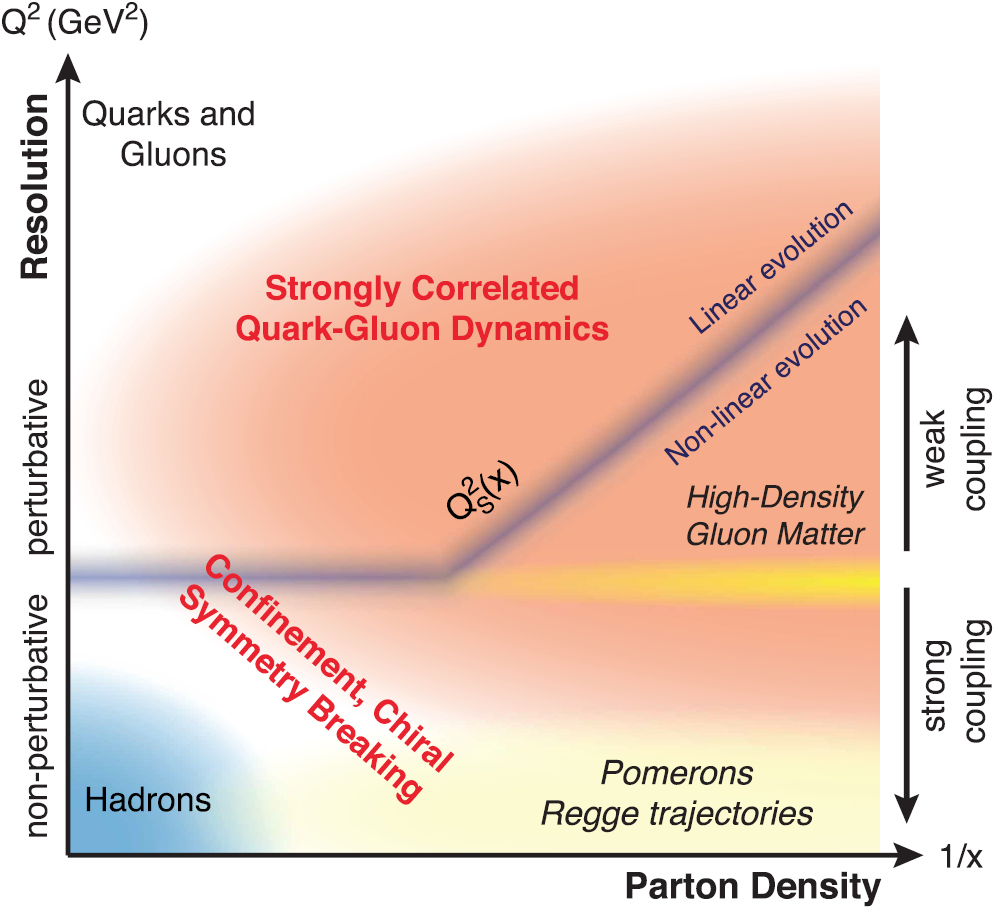}
}
  \caption{\label{fig:eic_scale}  Sketch of the squared momentum transfer $Q^2$ depicted as a function of parton energy density.  Pomeron interactions are dominant in the high parton density region with strong coupling, corresponding to the non-perturbative QCD scale.  Reprinted with permission from IOP Publishing~(\cite{Aschenauer:2017jsk}).}
\end{wrapfigure}
\subsection{Low Bjorken-$x$}
\label{sec:lowx}
Although the proton was discovered in the early twentieth century, it was believed to be a fundamental particle for about 50 years, until collider experiments proved otherwise. Since the proton is not an elementary particle, like the electron or photon, it cannot be treated as a point particle. The proton was determined to have a radius (currently measured as $0.8409\pm0.0004$ fm ~(\cite{ParticleDataGroup:2024cfk})) and found to contain partons~(\cite{Breidenbach:1969kd}), and therefore is not a point particle. In later experiments at HERA, the parton distributions were calculated for the vquarks as well as for the gluon~(\cite{H1:1996zow}). The results showed that ``the gluon density rises significantly for smaller values of $x$''~(\cite{H1:1996zow}). 

In Figure~\ref{fig:x_scale}, an image of the proton is shown for three different values of Bjorken-$x$. In the largest Bjorken-$x$ region, the proton is imaged containing three discrete valence quarks. Moving towards smaller Bjorken-$x$, the nucleus contains more than three quarks, but the constituents remain discrete. In the smallest Bjorken-$x$ region, the number of quarks and gluons is so large that the distribution becomes approximately continuous. Smaller Bjorken-$x$ values imply higher gluon densities. In the non-linear dynamics regime, gluons are expected to radiate and recombine at the same rate~(\cite{Aschenauer:2017jsk}). The low $Q^2$ and small Bjorken-$x$ phase space corresponds to high parton density, as depicted in the lower right region of Figure~\ref{fig:eic_scale}. This region falls within the strong coupling $\alpha_s$, where perturbation theory does not hold.

\subsection{Pomerons}
\label{sec:pomerons}
Pomerons (\PP) are a family of complexly structured objects that contain an even number of gluons and are described within the framework of Regge Theory~(\cite{Regge:1959mz}), which was proposed in 1959 and holds for Bjorken-$x$ values around $x<0.07$~(\cite{Donnachie:1998gm}).  The simplest form of a pomeron is a system of two bound gluons.  Measurements at, for example, the Intersecting Storage Rings at CERN showed the proton-proton total cross section increases with increasing collision energy~(\cite{Baksay:1978sg}).  Theoretical physicists Geoffrey Chew and Steven Frautschi introduced the pomeron trajectory to explain the experimental results, based on work by Isaac Pomeranchuk~(\cite{Berestetsky:1961zat,Gribov:1962gb,Fadin:1975cb,Kuraev:1977fs}).  Later, the HERA experiments at DESY in the 1990s determined that ZEUS~(\cite{ZEUS:2002wfj}) and H1~(\cite{H1:2005dtp}) data were consistent with the pomeron trajectory~(\cite{Frankfurt:2013ria}).  Both experiments measured the diffractive process known as photoproduction, which involves a pomeron interaction from a hadronic target, and will be discussed in more detail in Section~\ref{sec:diffractive}.  Please see~(\cite{Frautschi:1962doa,Kaidalov:1982xe}) for more information on Regge theory, and (\cite{Pierog:2013ria}) for an example of a current theoretical model with pomerons.

\section{Elastic Processes in Fixed Target and Hadron Colliders}
\label{sec:elastic}
In this section, a selection of elastic scattering measurements from fixed target and hadron colliders will be discussed.  The results are taken from a variety of different experimental collaborations, including the STAR experiment at RHIC, the D0 experiment at Fermilab, the TOTEM, ATLAS, and CMS experiments at the LHC, and data from SLAC and ISR.  The measurements were published over the time frame $1969-2024$, with the oldest results from SLAC and the most recent from the STAR Collaboration.
\subsection{Particle Interactions in Elastic Processes}
\begin{figure}[t!]
  \begin{subfigure}[c]{0.66\textwidth}
  \hspace{13mm}
    \includegraphics[height=0.27\textwidth]{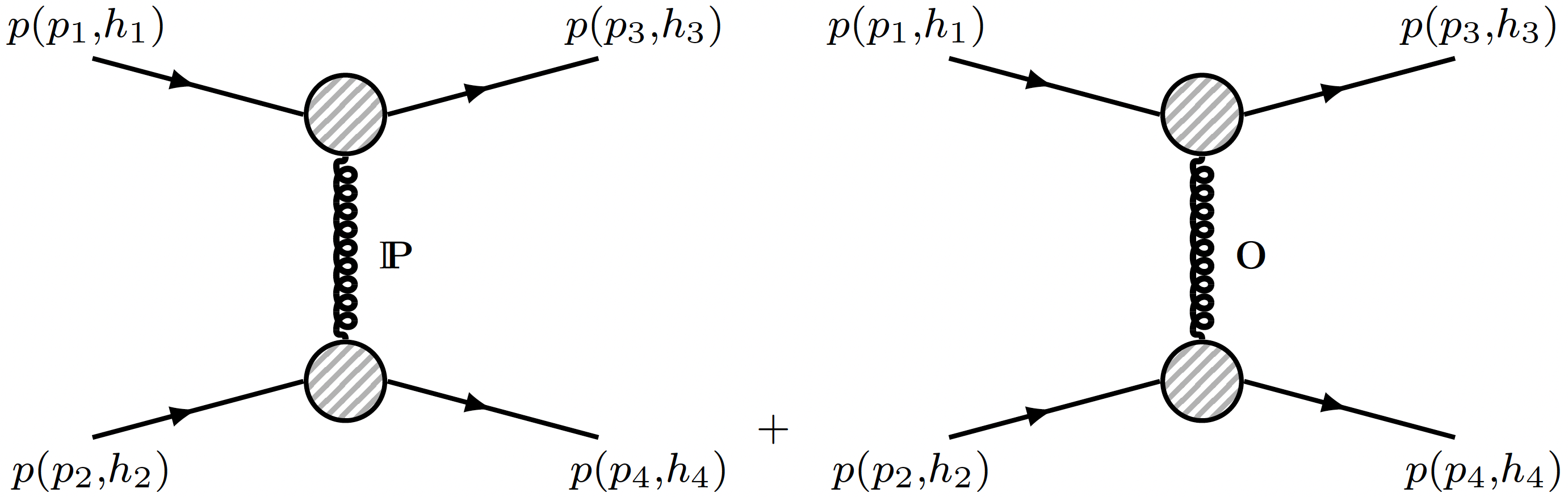}
  \end{subfigure}
 \hfill
 \hspace{5mm}
  \begin{subfigure}[c]{0.66\textwidth}
    \includegraphics[height=0.265\textwidth]{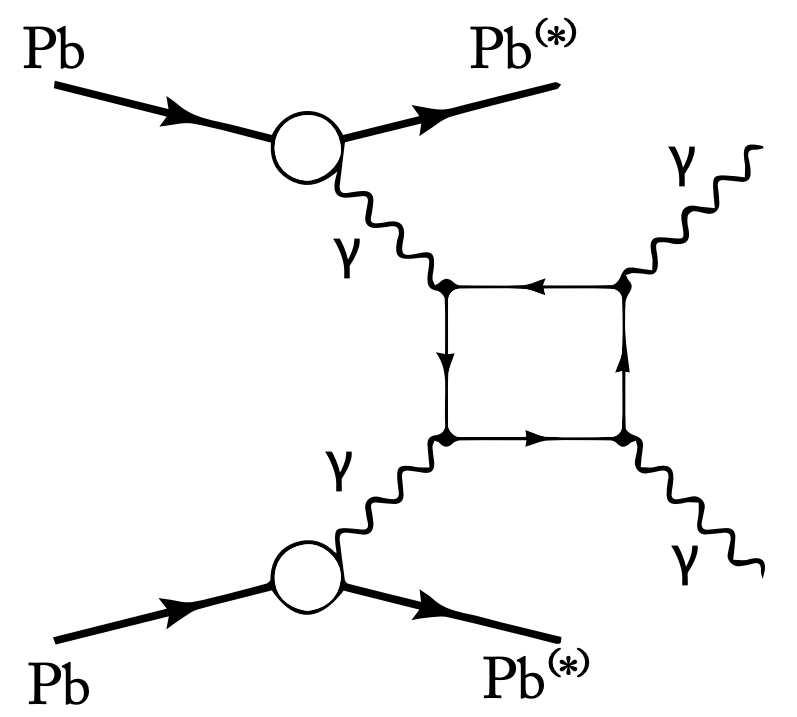}
     \end{subfigure}
  \caption{\label{fig:elastic_diagrams} Elastic scattering in hadron-hadron collisions proceeds through pomeron exchange (left) supplemented by odderon exchange (middle). A photon-photon interaction (right) is depicted between two passing Pb nuclei in an ultra-peripheral hadronic collision.  Reprinted with permission from Springer~(\cite{Sawasdipol:2023gro}) and Elsevier~(\cite{CMS:2018erd}).}
\end{figure}

Elastic scattering in high-energy nuclear physics involves processes that are not well understood. In hadron-hadron collisions, elastic scattering proceeds through pomeron exchange (left diagram) supplemented by odderon exchange (middle diagram)~(\cite{Sawasdipol:2023gro}), as shown in Figure~\ref{fig:elastic_diagrams},. Please see Sec.~\ref{sec:odderons} for more discussion on odderons.  A photon-photon interaction in elastic scattering (right diagram in Fig.~\ref{fig:elastic_diagrams}) is depicted between two passing Pb nuclei in an ultra-peripheral hadronic collision~(\cite{CMS:2018erd}). There are no particles produced during an elastic interaction, since the total energy of the particles before the interaction must be equal to the total energy of the particles after the interaction.  

\subsection{Early Elastic Scattering Measurements at SLAC and ISR}
\label{sec:slac_isr}

\begin{minipage}[tbh]{0.52\textwidth}
\vspace{-0mm}
\begin{BoxTypeA}[chap1:box1]{Proton Contains Point-Like Internal Structure (1969) }
\label{sec:slac}

One of the most important discoveries in the study of high-energy particle colliders was the measurement of elastic versus deep inelastic scattering in fixed target $e+p$ collisions at the Stanford Linear Accelerator.
  
The results of the deep inelastic scattering measurements, shown in Figure~\ref{fig:slac}, display a contrasting dependency on $q^2$ compared to the smoothly falling elastic scattering cross section~(\cite{Breidenbach:1969kd}).  The inelastic cross section was measured at three different energies, $W$, at 2, 3, and 3.5 GeV, corresponding to the solid circle, x, and triangle data points.  The observable $W$ is ``the invariant mass of the recoiling target system''~(\cite{Friedman:1991nq}) defined as $ W^2=2M(E-E')+M^2-q^2$, where $E-E'$ is the energy loss of the electron, $M$ is the mass of the proton, $q^2=EE'(1-cos\theta)$, and $\theta$ is the scattering angle.  In order to remove the photon propagator $q^2$ dependence from the inelastic cross section results, the measurements are scaled by the Mott cross section~(\cite{Breidenbach:1969kd}).  

The resulting measurements show that as $W$ increases, the inelastic cross-section dependence on $q^2$ decreases.  The falling slope of the elastic measurements is consistent with the proton acting as an extended object, supporting the idea that the electron is probing the surface of the proton.  However, the slope approaching horizontal with increasing energy is consistent with a sea of point-like objects, supporting the idea that the electron is probing deep inside a proton that contains internal structure.  The inelastic cross-section results substantiated the theory of the Quark Model as well as Bjorken scaling.  The 1990 Nobel Prize in Physics was awarded jointly to the three key researchers who led the SLAC-MIT team to the discovery that the proton contains internal, point-like structure:  Jerome I. Friedman, Henry W. Kendall, and Richard E. Taylor.  Although James Bjorken did not receive a Nobel Prize for his work on Bjorken scaling, in 2015, he was awarded both the Wolf Prize and the High Energy and Particle Physics Prize of the European Physical Society.  For more information on the SLAC experiments and the discovery that the proton contains internal structure, please see Ref.~(\cite{Friedman:1991nq}).  

\end{BoxTypeA}
\end{minipage} \hfill\begin{minipage}[tbh]{0.44\textwidth} 
    \includegraphics[width=0.98\linewidth]{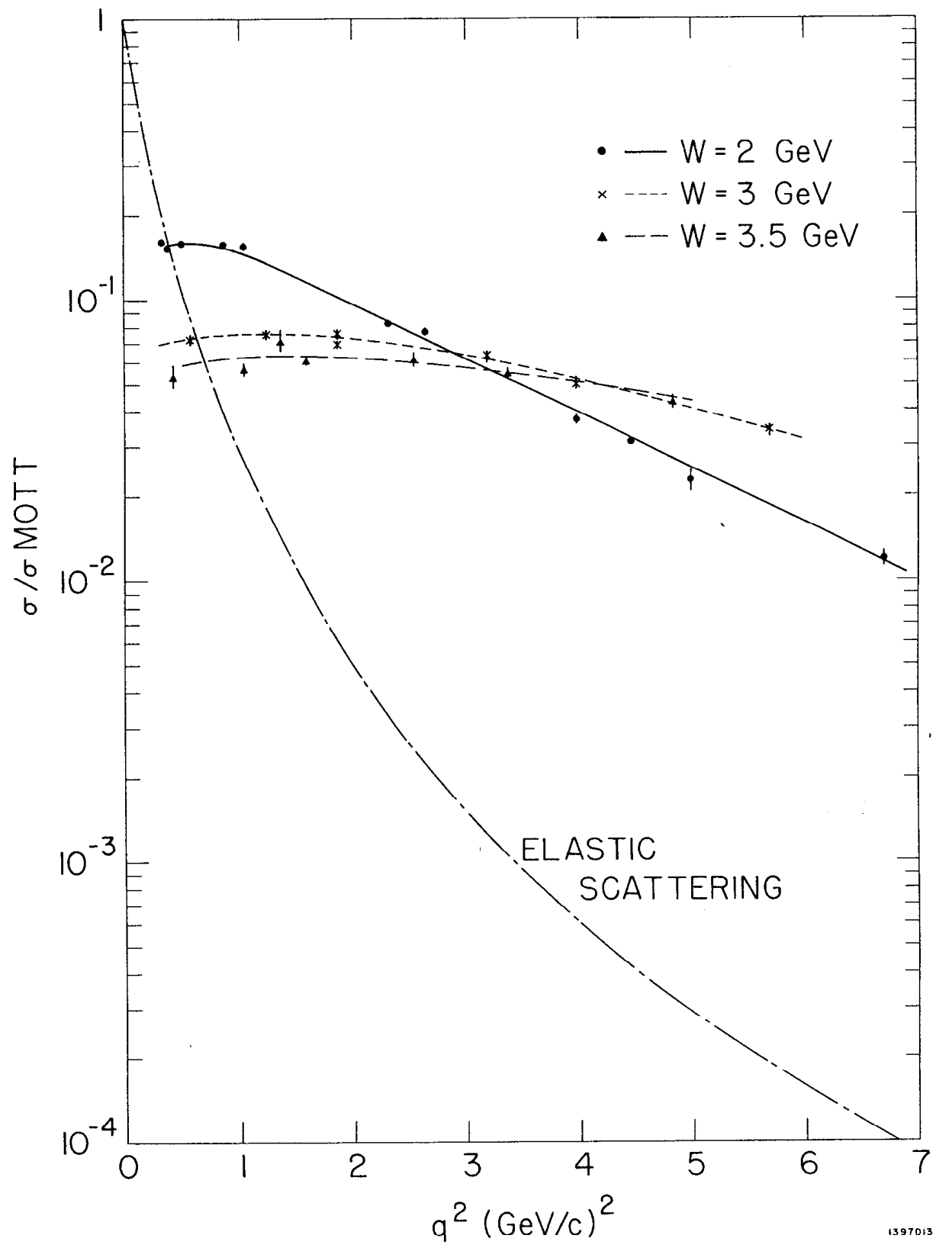}
    \captionof{figure}{The elastic scattering cross section as measured in electron-proton fixed-target collisions at SLAC showed a contrasting dependency on $q^2$ compared to inelastic cross section measurements.  Reprinted with permission from the American Physical Society~(\cite{Breidenbach:1969kd}).}
\label{fig:slac}
\end{minipage}

\clearpage 

\begin{minipage}[tbh]{0.42\textwidth}
    \includegraphics[width=1\linewidth]{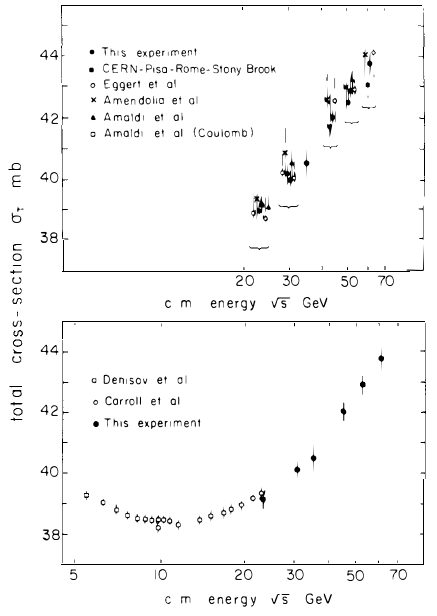}
    \captionof{figure}{The total cross section in $p+p$ collisions for energies 23.5-62.5 GeV at the ISR compared to previous measurements.  Please see the text for the complete list of sources.  Reprinted with permission from Springer~(\cite{Baksay:1978sg}).}
\label{fig:isr}
\end{minipage} \hfill
\begin{minipage}[tbh]{0.52\textwidth}
\vspace{-0mm}
\begin{BoxTypeA}[chap1:box1]{Total Cross Section Increases with Increasing Collision Energy (1973)}
\label{sec:isr}

The CERN Intersecting Storage Rings, operational beginning in 1971, was the first hadron collider ever built.  It was developed to achieve higher center-of-mass collision energies, with a maximum energy of $\sqrt{s}=62.5$~GeV in $p+p$ or $p+\bar{p}$ collisions, making it the most powerful accelerator in the world at the time.  The ISR was capable of accessing new, unexplored energy ranges.  In Figure~\ref{fig:slac}, published in 1978, both the upper and lower panels show the total cross section measurements in $p+p$ collisions as a function of the $\sqrt{s}$ center of mass energy.  The upper panel includes comparisons with previous ISR measurements, while the lower panel includes comparisons with other experiments.  

In the bottom panel of Figure~\ref{fig:isr}, the open data points \textit{Denislov, et. al.} and \textit{Carroll, et. al.} correspond to measurements from lower energy fixed target experiments.  At the upper range of the fixed target measurements, there is the suggestion of an increasing cross-section.  The solid data points represent ISR measurements from 1978, reaching a maximum collision energy of 62.5 GeV.  The results were determined to increase by $11.8 \pm 1.5$\% over the measured energy range of $23.5-62.5$ GeV.  The data can be described by a logarithmic function of the form $\sigma_{T} \sim (\mathrm{ln}~s/s_{0})^x$, where $s_0$ is the scale factor.

In the upper panel of Figure~\ref{fig:isr}, the measurements are compared to previous ISR results, including the results from 1973 when the total cross section was first discovered to increase with increasing collision energy~(\cite{Amaldi:1973yv}).  The results were surprising at the time, and the measurements were repeated numerous times, as seen in Figure~\ref{fig:isr}.  The ISR measurements were determined to be consistent, and the total $p+p$ cross section, the inelastic $p+p$ cross section, and the elastic $p+p$ cross section were all found to increase with increasing collision energy~(\cite{Baksay:1978sg}). As seen from the upper panel, the trend appears consistent for collision energies approximately above 20 GeV.  For more information on the discovery that the total proton cross section increases with increasing energy, please see Ref.~(\cite{Amaldi:2015jhq}).  Figure~\ref{fig:isr} includes work from the following sources~(\cite{Amaldi:1971kt,CERN-Pisa-Rome-StonyBrook:1976mtu,Eggert:1975bd, Amendolia:1973uj, Amaldi:1973yv, Amaldi:1972uw, Denisov:1971jb, Carroll:1975xf}).    

\end{BoxTypeA}
\end{minipage}

\subsection{Evidence for Odderon Exchange}
\label{sec:odderons}

\begin{figure}[b!]

  \begin{subfigure}[c]{0.45\textwidth}
    \includegraphics[height=0.84\textwidth]{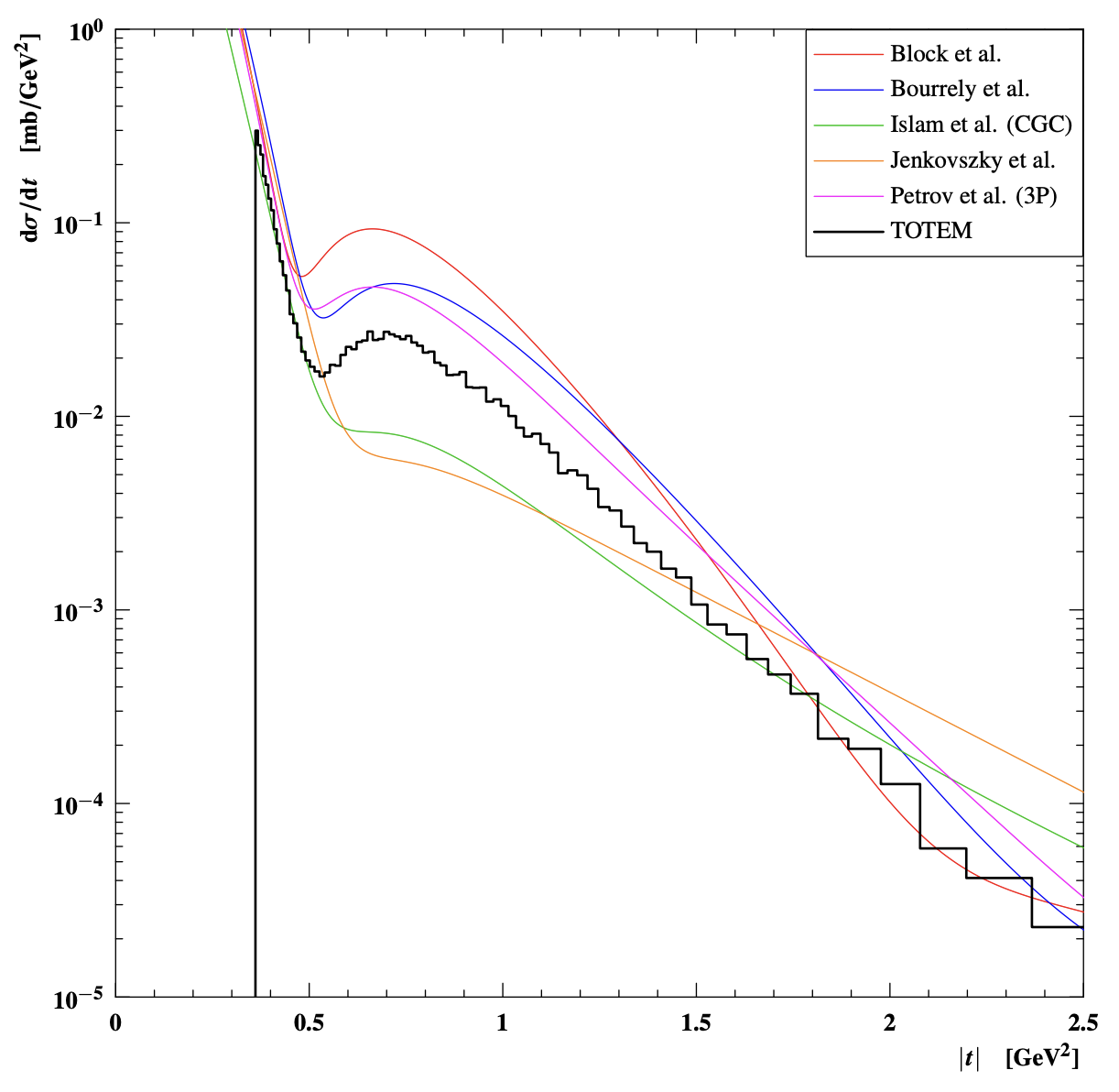}
  \end{subfigure}
 \hfill
  \begin{subfigure}[c]{0.45\textwidth}
    \includegraphics[height=0.84\textwidth]{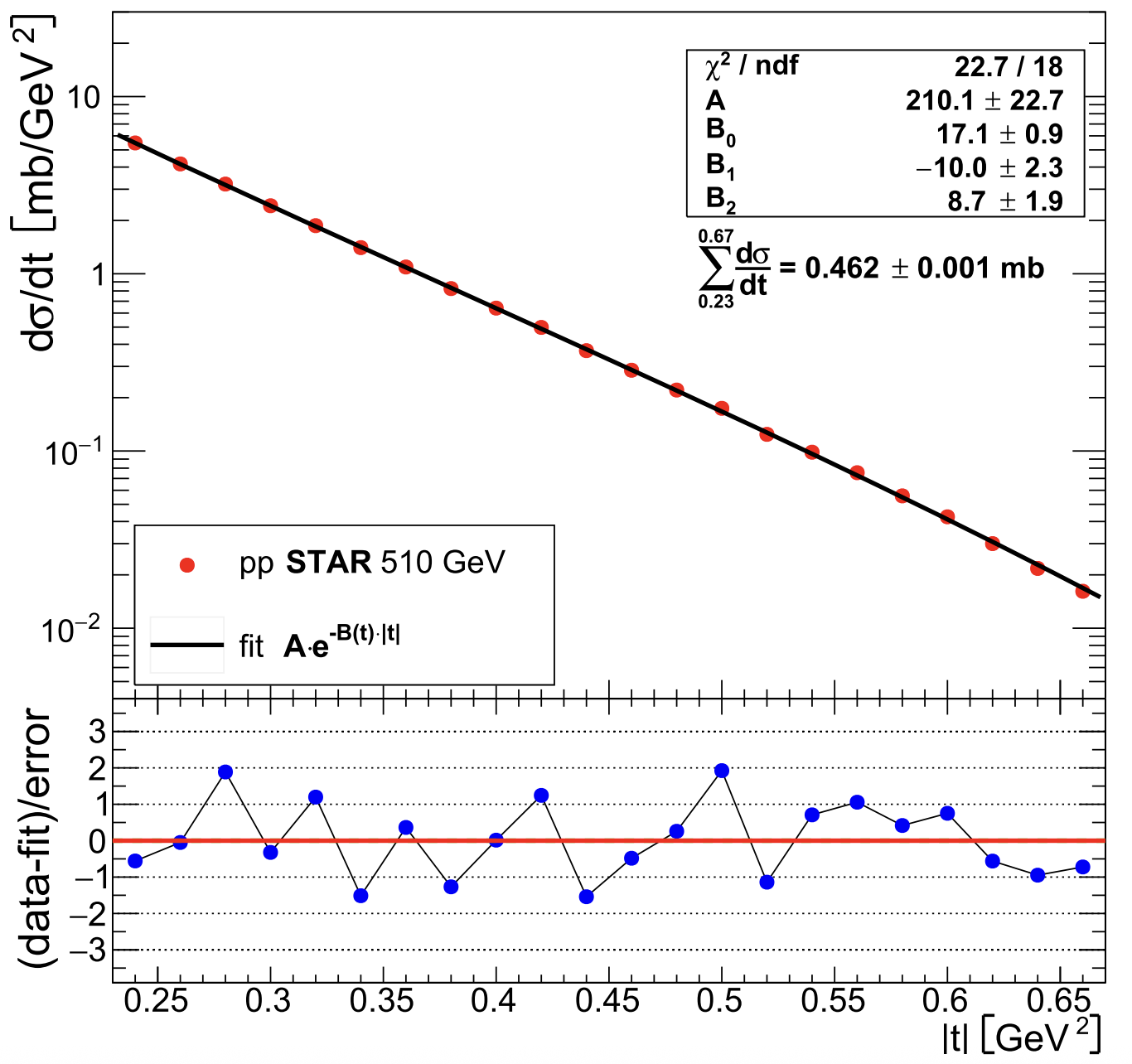}
     \end{subfigure}
  \caption{\label{fig:totem1} Left:  The $p+p$ elastic cross section at $\sqrt{s}$=7~TeV as a function of $|t|$, measured by the TOTEM Collaboration compared to theoretical models~(\cite{Block:2011uy, Bourrely:2002wr, Islam:2008sfk, Jenkovszky:2011hu, Petrov:2002nt}).  Right: The elastic cross section in $p+p$ collisions as a function of $|t|$ at $\sqrt{s}$=510 GeV, as measured by the STAR Collaboration and fit with an exponential model~(\cite{Martynov:2018sga,Khoze:2018kna}).  Reprinted with permission from IOP Science~(\cite{TOTEM:2011vxg}) and Elsevier~(\cite{STAR:2023uqp}).   }
\end{figure}

Experimental results showing the total cross section in $p+p$ collisions increasing, such as the approximately 10\% rise over the ISR energy range as discussed in the previous section (Sec.~\ref{sec:slac_isr}), were initially explained through pomeron exchange~(\cite{Chew:1961ev}).   Later, an additional mechanism of odderon exchange was also included as a potential explanation~(\cite{Lukaszuk:1973nt}).   The odderon generally refers to a family of complex objects containing an odd number of gluons, where the simplest form is a three-gluon system.  Experimental evidence to support pomeron exchange was found through diffractive processes at HERA in the 1990s, which will be discussed in more detail in Sec .~\ref {sec:diffractive}.  According to Ref.~(\cite{Martynov:2018sga}), ``The clear evidence for Odderon has to come by comparing the data
at the same energy in hadron-hadron and antihadron-hadron scatterings''.  The elastic differential cross section as a function of $|t|$ is expected to differ in $p+p$ collisions compared to $p+\bar{p}$ collisions, based on the odd crossing amplitude associated with the odderon~(\cite{Royon:2023gkk}).  

\begin{wrapfigure}{r}{0.0\linewidth}
{
    \includegraphics[width=0.45\linewidth]{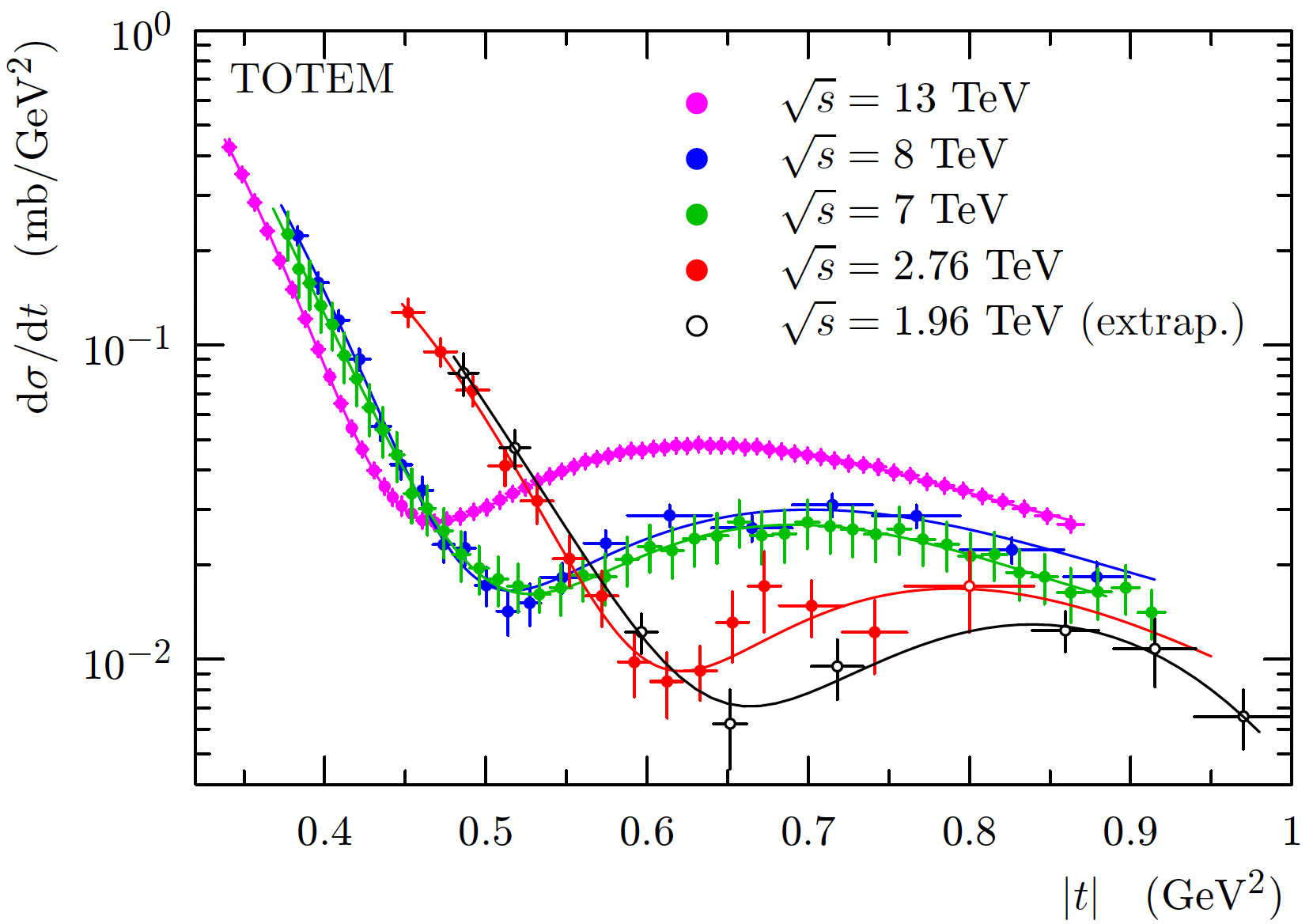}
    }
    \caption{\label{fig:totem2} The proton-proton elastic scattering cross section measurements in the minima region for different collision energies, measured by the TOTEM Collaboration~(\cite{TOTEM:2011vxg, TOTEM:2018psk, TOTEM:2015oop, TOTEM:2018hki}).  Reprinted with permission from the American Physical Society~(\cite{D0:2020tig}).\\ }
  {
    \includegraphics[width=1.0\linewidth]{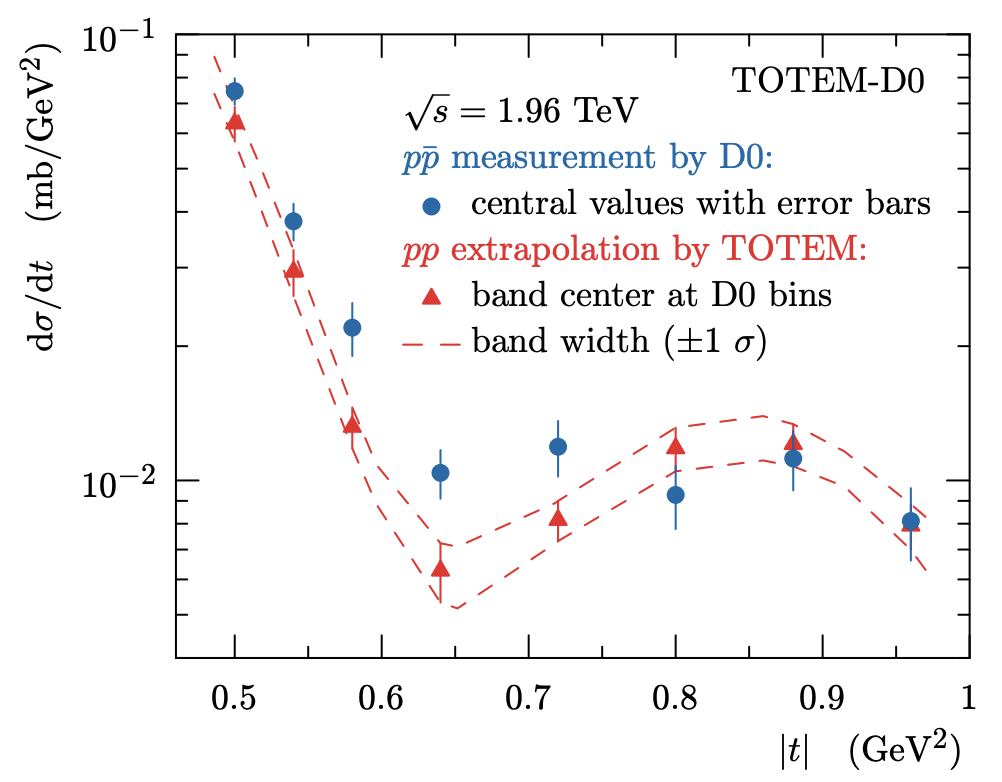}
    }
    \caption{\label{fig:totem3} The D0 elastic $p+\bar{p}$ cross section~(\cite{D0:2012erd}) compared to the extrapolated TOTEM elastic $p+p$ cross section, where both measurements feature a minimum in the distribution.  Reprinted with permission from the American Physical Society~(\cite{D0:2020tig}). }
\end{wrapfigure}

The physics objective of the TOTEM experiment is the measurement of elastic and diffractive scattering at Large Hadron Collider energies~(\cite{TOTEM:2008lue}). The first results from TOTEM are shown in Figure~\ref{fig:totem1}, with the proton-proton elastic scattering cross section at $\sqrt{s}$=7~TeV as a function of $|t|$, the squared four-momentum transfer~(\cite{TOTEM:2011vxg}). The data, published in 2011, show a minima region in the $d\sigma/dt$ distribution around $|t|$=0.4 GeV$^2$. The TOTEM Collaboration describes the region as ''a significant diffractive minimum'' and determined the value of the minimum to correspond to $|t| =(0.53\pm0.01$(stat)$\pm0.01$(syst)~GeV$^2$~(\cite{TOTEM:2011vxg}). The differential cross section is consistent with a power law function at the higher values of $|t|$, approximately around $|t|>1.5$~GeV$^2$. Since $|t|$ is equivalent to the momentum transfer squared, $Q^2$, low values of $|t|$ are generally considered to fall in the range of $1-2$ GeV$^2$, the energy range that coincides with the transition from perturbative to non-perturbative QCD. A consistent trend was seen in 2007 PHENIX measurements of the $\pi^{0}$ invariant cross-section in $p+p$ collisions at $\sqrt{s}=200$~GeV, where the spectra cannot be described by a single function across the full $p_T$ range~(\cite{PHENIX:2007kqm, Klein-Boesing:2004fwq}). Only the spectrum below $\sim1$ GeV/$c$ can be described by an exponential function. At values approximately greater than 2 GeV/$c$, only a power law function can describe the data. 

The STAR Collaboration measured the elastic scattering cross section in $p+p$ collisions at $\sqrt{s}$=510 GeV, covering the energy range above the Intersecting Storage Rings but below the Large Hadron Collider. In Figure~\ref{fig:totem1}, the results are shown on the right-hand side. STAR confirmed that the measurements are well described by an exponential function, although no clear minimum in the spectrum is evident. The fiducial region investigated by STAR is $0.23\leq-t\leq 0.67$~GeV$^2$. However, it is possible that a minimum could not be determined if it falls above $|t|=0.67$~GeV$^2$, to be discussed in more detail below.  Over the next several years, the TOTEM experiment performed measurements of the $p+p$ elastic cross section in $\sqrt{s}$=2.76, 7, 8, and 13~TeV collisions, where a minimum region was seen with similar dependence on $|t|$ but with a shifting minimum value. Figure~\ref{fig:totem2} depicts the minima region in the $p+p$ elastic scattering cross section measured at different collision energies~(\cite{D0:2020tig}). The minimum is seen to shift to lower values of $|t|$ with increasing collision energy. This trend suggests that the lower RHIC collision energies would shift the minimum to larger $|t|$ values, possibly larger than the $\sim0.62$ value measured by TOTEM at $\sqrt{s}=2.76$~TeV.  In Figure~\ref{fig:totem3}, the TOTEM experiment compared results of the $p+p$ elastic cross section measured at LHC energies with previously published D0 Collaboration results~(\cite{D0:2020tig}) to look for evidence of odderon exchange.   

The D0 Collaboration measurements were recorded in $p+\bar{p}$ collisions at 1.96~TeV~(\cite{D0:2012erd}).  In order to compare the results from the two experiments, the TOTEM Collaboration extrapolated the LHC recorded data to the same center-of-mass energy, as shown in Figure~\ref{fig:totem3}, which includes a $1\sigma$ uncertainty band on the extrapolated measurements. The results of the comparison analysis meet the $5\sigma$ significance threshold to declare the observation of odderon exchange. For more information on the theory of odderon exchange and its experimental signatures, please see Ref.~(\cite{Csorgo:2019ewn}). For more information on the TOTEM experiment, please see Ref.~(\cite{TOTEM:2008lue}). 

\clearpage 
\subsection{Evidence for Light-by-Light Scattering}

\begin{figure}[t!]
  \begin{subfigure}[b]{0.45\textwidth}
    \includegraphics[height=0.81\textwidth]{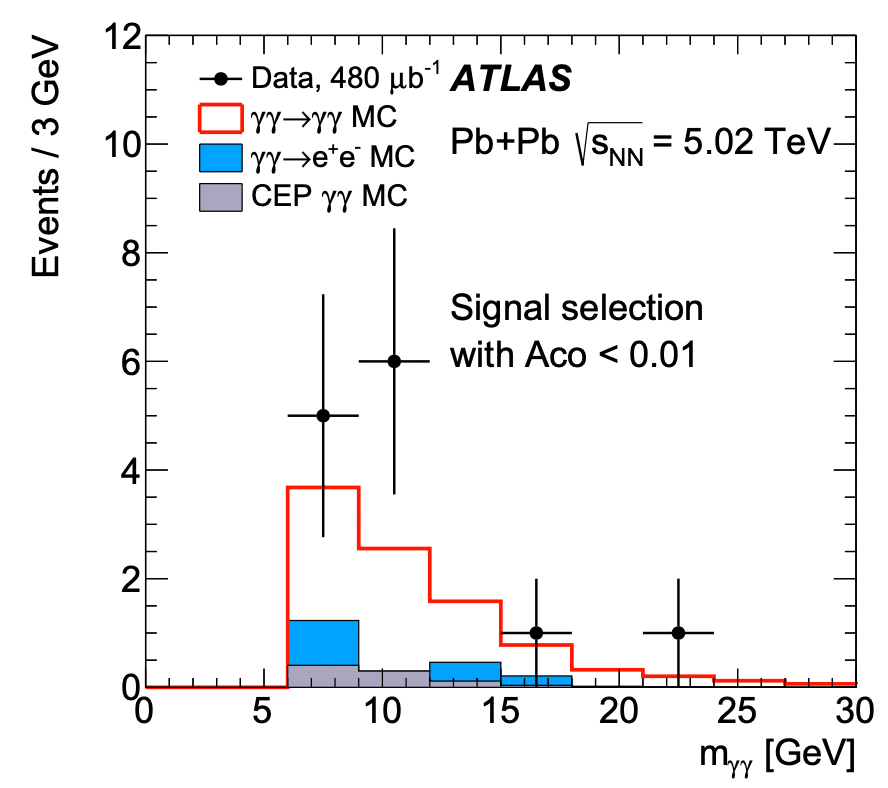}
  \end{subfigure}
 \hfill
  \begin{subfigure}[b]{0.45\textwidth}
    \includegraphics[height=0.79\textwidth]{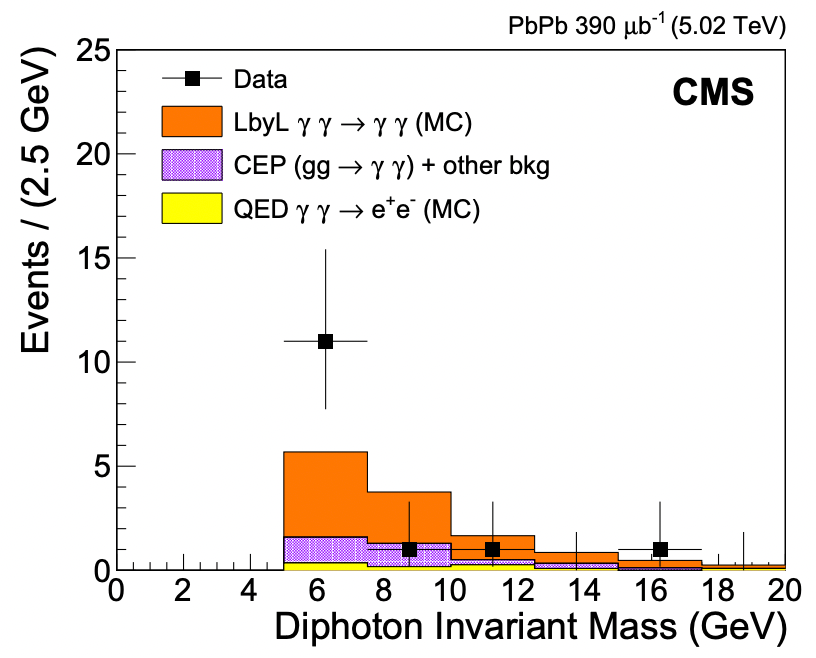}
     \end{subfigure}
  \caption{\label{fig:LbyL} Left: First measurement of vacuum fluctuation light-by-light scattering in ultra-peripheral heavy-ion collisions by the ATLAS collaboration.  Right:  Light-by-light scattering results confirmed by the CMS collaboration the following year.  Reprinted with permission from Nature~(\cite{ATLAS:2017fur}) and Elsevier~(\cite{CMS:2018erd}).}
\end{figure}
The ATLAS collaboration presented evidence for light-by-light scattering in ultra-peripheral Pb$+$Pb collisions with the LHC Run 2 data sample in 2017~(\cite{ATLAS:2017fur}), shown on the left-hand side of Figure~\ref{fig:LbyL}.  The measured process $(\gamma\gamma \rightarrow \gamma\gamma)$ is a quantum mechanical, or vacuum, fluctuation, and the cross section for such a process is considered extremely small.  Thirteen diphoton candidate events were observed in the data corresponding to an integrated luminosity of $480 \pm 30 \mu$b$^{-1}$.  The diphoton candidates were found to have a statistical significance of 4.4 standard deviations compared to the background-only hypothesis.  The fiducial cross section was measured to be compatible with Standard Model predictions within uncertainties.     
The CMS collaboration confirmed the ATLAS results the following year~(\cite{CMS:2018erd}), shown on the right-hand side of Figure~\ref{fig:LbyL}.  The results were similarly measured in ultra-peripheral Pb$+$Pb collisions, where fourteen diphoton candidate events were observed in the data corresponding to an integrated luminosity of $390 \mu$b$^{-1}$.  The fiducial cross section for the $(\gamma\gamma \rightarrow \gamma\gamma)$ process was consistent with Standard Model expectations and determined to have a statistical significance of 3.5 standard deviations compared to the background-only hypothesis.  Ultra-peripheral collisions were specifically selected to measure this process due to the rate of photon exchange between passing Pb nuclei being enhanced over $p+p$ collisions by $Z^2$.  

\section{Diffractive Processes in DIS and Hadron Colliders}
\label{sec:diffractive}
In this section, a selection of diffractive measurements from fixed target and hadron colliders will be discussed.  The results are taken from a variety of different experimental collaborations, including the GlueX experiment at CEBAF, the STAR experiment at RHIC, the ZEUS experiment at HERA, and the LHCb and ALICE experiments at the LHC.  The measurements were published over the time frame $1996-2024$, with the oldest results from ZEUS and the most recent results from the LHCb collaboration.
\subsection{Particle Interactions in Diffractive Processes}
\label{sec:interactions_diff}
\begin{figure}
\centering
    \includegraphics[width=0.8\linewidth]{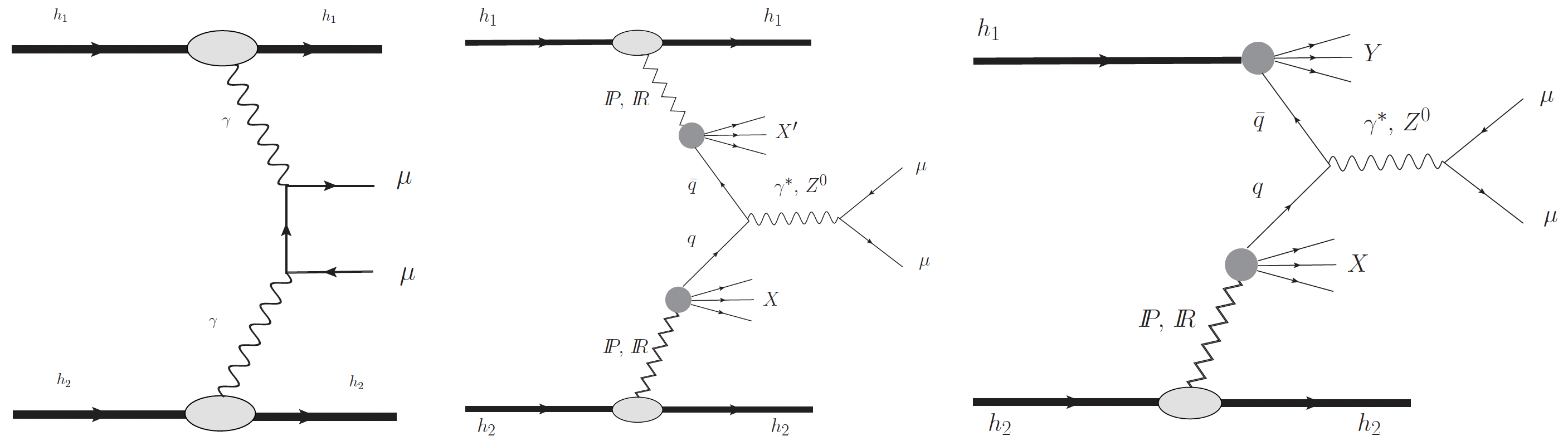}
    \captionof{figure}{Diagram showing three diffractive processes available in hadron-hadron collisions.  From left to right:  photon-photon ($\gamma$-$\gamma$), pomeron-pomeron (\PP-\PP), and photon-pomeron (photo-nuclear) interactions ($\gamma$-\PP).  Note that photo-nuclear interactions are also commonly known as \textit{photoproduction}.  Reprinted with permission from the American Physical Society~(\cite{Goncalves:2018gca}). }
    \label{fig:diff_diagrams}
\end{figure}

There are three main diffractive interactions in which particle production can proceed~(\cite{Goncalves:2018gca}). The term \textit{diffractive} relates to the diffraction pattern from the scattering of light observed in optical experiments~(\cite{Abramowicz:1991xz}). In the leftmost diagram of Figure~\ref{fig:diff_diagrams}, the photon-photon ($\gamma$-$\gamma$) interaction is shown to produce a pair of dimuons. This interaction is governed by the electromagnetic force, and is also referred to as \textit{double diffractive}. In the middle diagram, the pomeron-pomeron (\PP-\PP) interaction produces a pair of muons. This interaction is governed by the strong nuclear force and is also considered \textit{double diffractive}. For more information on pomerons, please see Section~\ref{sec:pomerons}. In the diagram on the right, the photon-pomeron interaction ($\gamma$-\PP) is shown producing a pair of dimuons. This interaction involves both the electromagnetic and strong force, and is referred to as \textit{single diffractive}, although more commonly known as photoproduction.  Electroproduction is another possible diffractive interaction, although it will not be discussed here (please see Ref.~(\cite{H1:1996gwv}) for more information on electroproduction at HERA).  It is estimated that up to 40\% of the total cross section at LHC energies could be contributions from diffractive processes~(\cite{ParticleDataGroup:2020ssz}). 

In hadronic collisions, such as $p+p$ or A$+$A collisions at RHIC or the LHC, all three of the diffractive processes shown in Figure~\ref{fig:diff_diagrams} are possible, since hadrons are composite particles composed of quarks and gluons. There is no such internal structure inside electrons. Therefore, in colliders with electron and hadron beams, such as HERA or the upcoming Electron-Ion Collider (see Section~\ref{sec:future}), \PP-\PP~ interactions are not possible. However, $\gamma$-$\gamma$ interactions and photoproductiond can occur in $e$$+$A colliders. In colliders with electron-positron ($e^{+}e^{-}$) beams, such as the SuperKEKB, only $\gamma$-$\gamma$ interactions are possible.  

\subsection{The $F_2$ Structure Function}
The $F_2(x, Q^2)$ structure function of the proton was measured in the inclusive $e+p$ scattering cross section by H1 and ZEUS in 1993~(\cite{H1:1993jmo, ZEUS:1994rmp}) and again in 1996 with approximately ten times more statistics~(\cite{H1:1996zow,ZEUS:1996uid}).  The $F_2$ structure function is related linearly to the parton distribution functions (PDFs) that collectively constitute the number of quarks and gluons with an $x$ and $Q^2$ within the proton.  In addition to the structure function depending on $x$ and $Q^2$, it also depends on $A$, the number of nucleons inside a nucleus~(\cite{EuropeanMuon:1983wih}).  For more information on the $F_2$ structure function and parton distribution functions, please see the text by M. Thompson~(\cite{thomson2013modern}). 

\begin{figure}[t!]
 \begin{subfigure}[c]{0.45\textwidth}
    \includegraphics[height=0.74\textwidth]{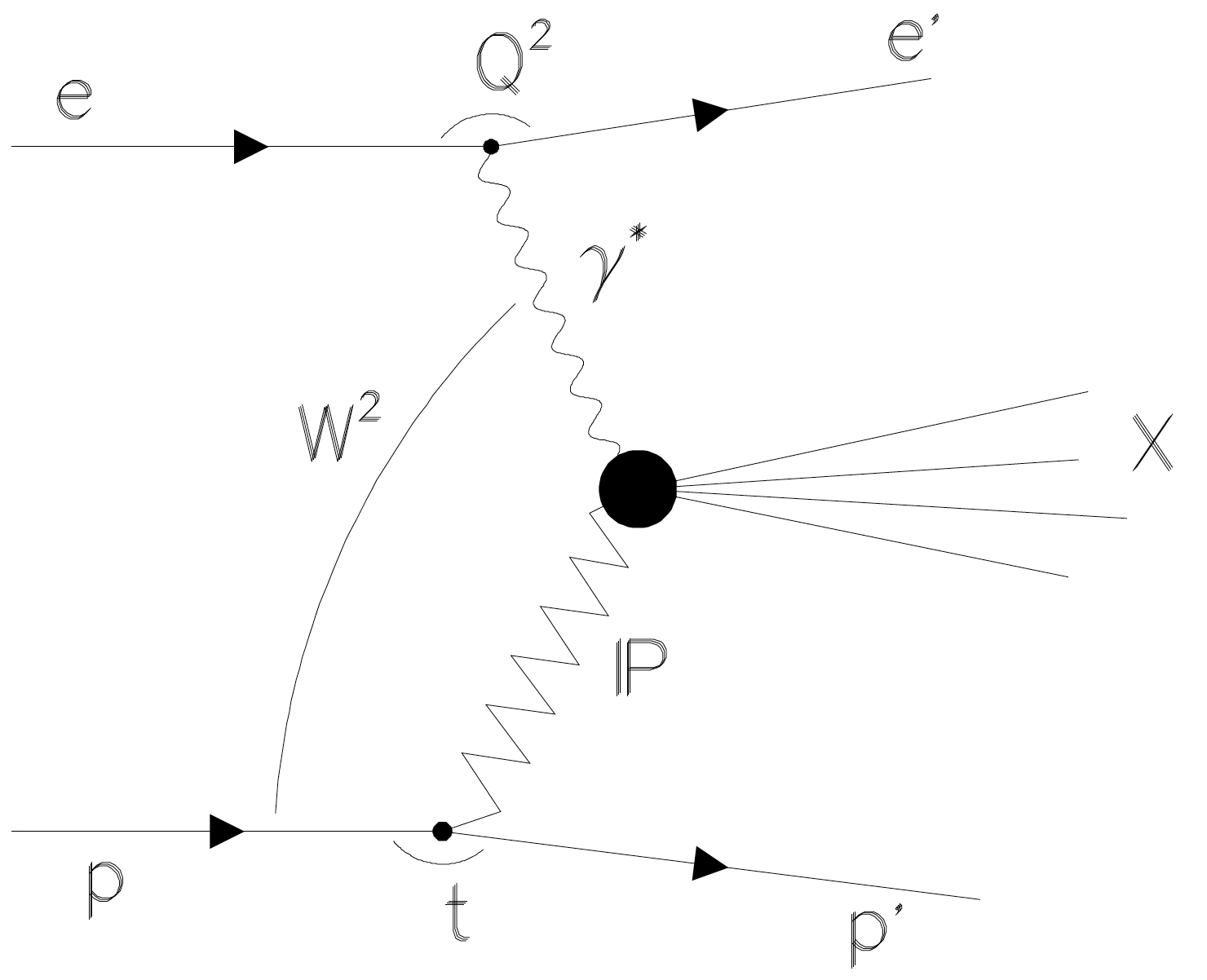}
  \end{subfigure}
 \hfill
  \begin{subfigure}[c]{0.45\textwidth}
    \includegraphics[height=0.74\textwidth]{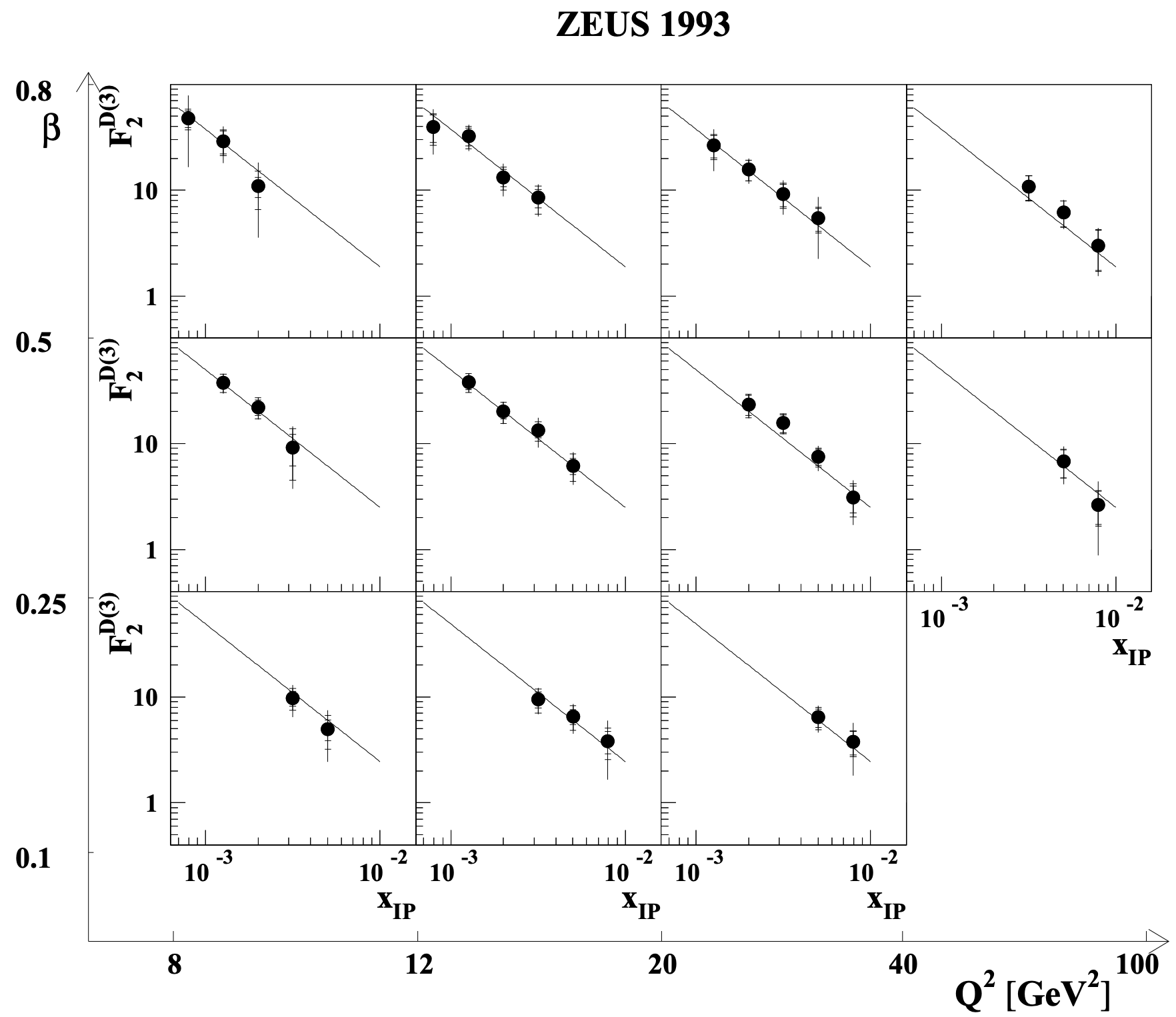}
     \end{subfigure}
  \caption{\label{fig:diff_f2}  Left:  Photoproduction in $e+p$ collisions is depicted with a virtual photon probing the pomeron from the proton, where $W^2$ is the squared center-of-mass energy of the photon-proton system.  Right:  The diffractive structure function $F_{2}$ as a function of $\mathrm{x_{_{IP}}}$ for different values of $Q^2$ and $\beta$, measured by the ZEUS Collaboration. Please see Ref.~(\cite{Bjorken:1973gc,Buchmuller:1994yx}) for more details regarding $\mathrm{x_{_{IP}}}$, $\beta$, and the model parametrization.  Reprinted with permission from Springer~(\cite{ZEUS:1995sar}).    
  }
\end{figure}

\begin{BoxTypeA}[chap1:box1]{Evidence for Pomeron Internal Structure (1995)}

One of the most cited results published by the HERA experiments was the measurement of the $F_2$ structure function of the proton~(\cite{H1:1996zow, ZEUS:1996uid}) around 1996.  In these studies, it was found that ''The gluon density rises significantly for decreasing values of $x$ " ~(\cite{H1:1996zow}), such that the gluon density grows relative to the quark densities when moving towards lower values of Bjorken-$x$.  A similar study was explored a few years later by both experimental collaborations to measure the \text{diffractive} $F_2$ structure function.  Referencing the left-hand side of Figure~\ref{fig:diff_f2}, diffractive production at HERA is understood to proceed through photoproduction.  Photoproduction in electron-proton collisions involves a virtual photon probing the pomeron from the proton, where $W^2$ is the squared center-of-mass energy of the virtual photon-proton system.  Since the structure function is related to the parton distribution functions of a composite particle, the measurement of the diffractive $F_2$ structure function implies that the pomeron itself is a composite particle.  The simplest form of the proton is a composite particle consisting of three valence quarks.  In a similar comparison, the pomeron is often described in its simplest form as a composite particle consisting of two gluons~(\cite{LHCb:2025fzk}).  Both H1 and Zeus Collaborations determined that the diffractive structure function contains quark and gluon components, and the virtual photon involved in the photoproduction scatters off a point-like quark within the pomeron~(\cite{ZEUS:1995sar}).

The ZEUS Collaboration compared the diffractive structure function  $F_2^{D(3)}$, or the structure function of the pomeron, with several different model calculations, as shown in the right-hand side of Figure~\ref{fig:diff_f2}.  The $\beta$ and $Q^2$ values were varied as denoted along the outer x and y axes, where $\beta$ is the momentum fraction carried by the quark within the pomeron.  The $\beta$ variable is understood to serve a similar role for the pomeron as the Bjorken-$x$ variable for the proton.  The fit results from ZEUS for the pomeron trajectory parameter $\alpha$ assuming the Regge Theory framework were found to be consistent with H1 results of the corresponding measurement~(\cite{H1:1995cha}). 
\end{BoxTypeA}

\subsection{Photoproduction at HERA, CEBAF, and LHC}

\begin{wrapfigure}{r}{0.0\linewidth}
  {
\includegraphics[width=0.5\linewidth]{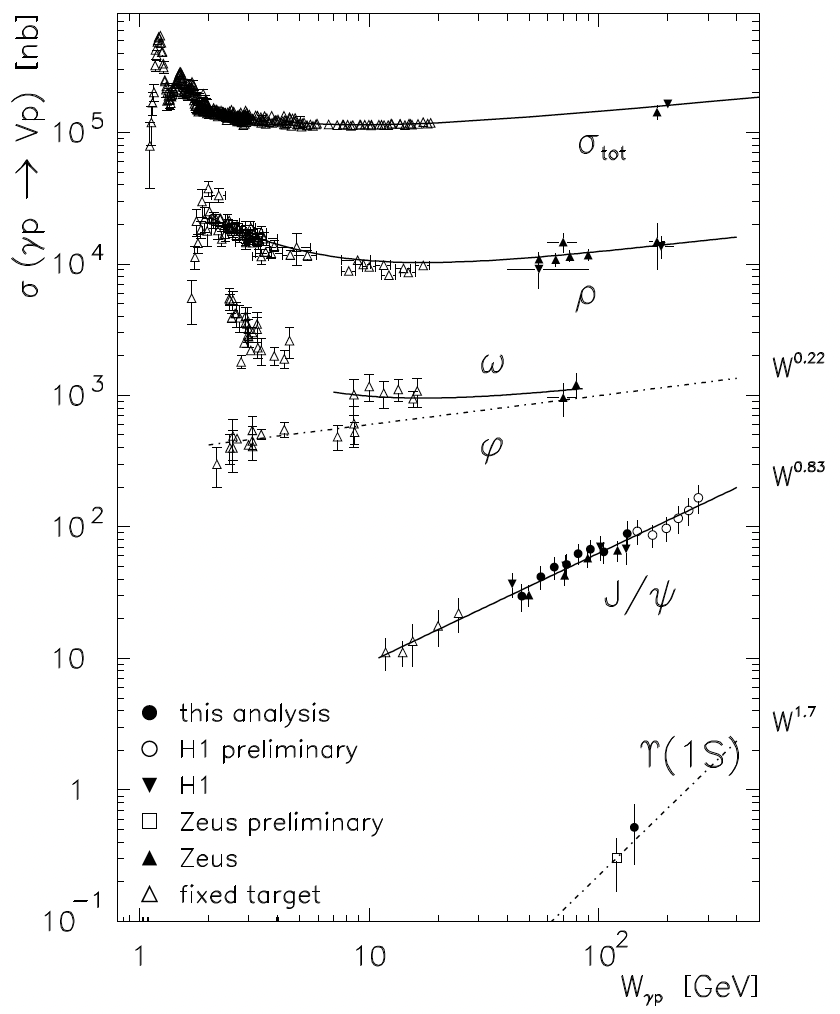}
}
  \caption{\label{fig:hera} The cross section measurements for vector mesons 
  as a function of $W_{\gamma p}$, the total center-of-mass energy of the photon-proton system, as measured by the H1 Collaboration.  Please see the text for the partial list of sources.  Image Credit: P. Merkel, Ph.D. Thesis (University of Hamburg)~(\cite{Merkel:1999hd}). \\\\}

  {
    \includegraphics[width=1.0\linewidth]{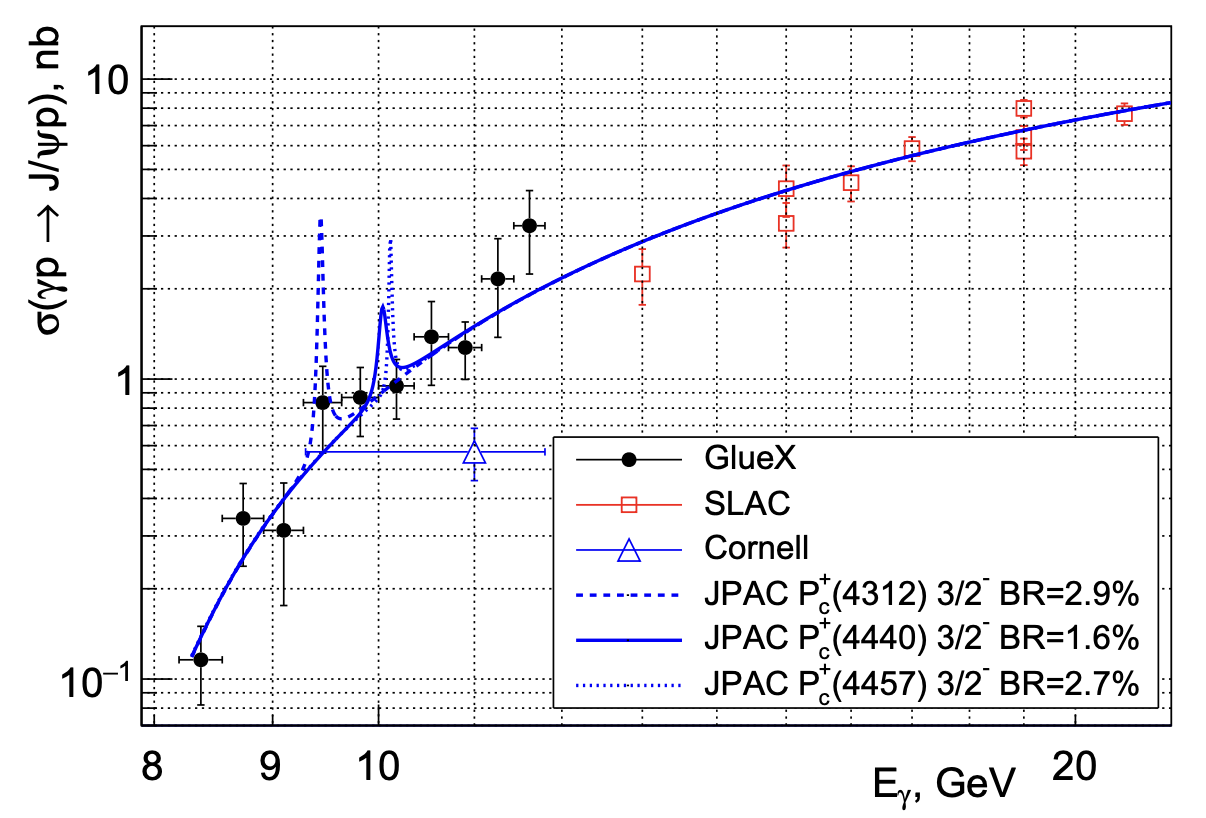}
    }
    \caption{The $J/\psi$ photoproduction cross section, measured by the GlueX Collaboration, includes previous SLAC~(\cite{Gittelman:1975ix}) and Cornell~(\cite{Camerini:1975cy}) measurements.  The data are compared to model predictions~(\cite{HillerBlin:2016odx, Brodsky:2000zc, Kharzeev:1999jt}).  Reprinted with permission from the American Physical Society~(\cite{GlueX:2019mkq}).}
\label{fig:gluex}
\end{wrapfigure}
Photoproduction is the most widely studied diffractive interaction.  As previously described, the interaction involves a photon and a pomeron, which is expected to share the quantum numbers of the vacuum~(\cite{Merkel:1999hd}).  The quantum numbers of the photon are $J^{PC}=1^{--}$, and the interaction is dominated by the quantum numbers of the photon.  Particles with the same quantum numbers as the photon are known as \textit{vector mesons}, and include $J/\psi$, $\rho(770)^{0}$, $\phi(1020)$, $\Upsilon(1S)$, and others~(\cite{ParticleDataGroup:2020ssz}).  The most widely measured particles produced through photoproduction are vector mesons.  For more information on the Vector Dominance Model, see Ref.~(\cite{SAKURAI19601}). 

HERA, the Hadron Electron Ring Collider at DESY, operated from $1992-2007$, during which the H1, HERA-B, HERMES, and ZEUS experiments were active.  Figure~\ref{fig:hera} shows the cross section measurements for vector mesons $\rho(770)^{0}$, $\omega$, $\phi(1020)$, $J/\psi$, and $\Upsilon(1S)$ as a function of $W_{\gamma p}$, the total center-of-mass energy of the virtual photon-proton system, as measured by the H1 Collaboration.  The total photoproduction cross section, denoted $\sigma_{tot}$, is shown at the top of the figure.  The corresponding cross section measurements for each vector meson are shown in increasing mass order, from lightest ($\rho(770)^{0}$) to heaviest ($\Upsilon(1S)$).  Comparing the different measurements, it can be seen that above a certain $W_{\gamma p}$, the measurements follow a linear trend that increases with energy.  For values loosely around  $W_{\gamma p} < 10$ GeV, the measurements for $\rho(770)^{0}$ and the total photoproduction cross section begin to drift away from the linear trend.  This behavior likely corresponds to the shift from perturbative QCD to non-perturbative QCD, since perturbative QCD models describe the $\Upsilon(1S)$ data well~(\cite{Frankfurt:2000ez}) and are consistent with \textit{hard} pomeron exchange~(\cite{Merkel:1999hd}).  The hard pomeron is likely representative of a valence quark interaction that is considered perturbative, see for example, the EPOS4HQ Model~(\cite{Zhao:2023ucp}).  Figure~\ref{fig:hera} includes work from the following sources~(\cite{ZEUS:1998cdr, H1:1999ujo, ZEUS:1997kpo, Denby:1983az, Binkley:1981kv, Merkel:1999qu}).  

More recently, the $J/\psi$ photoproduction cross section was measured by the GlueX Collaboration at CEBAF, the Continuous Electron Beam Accelerator Facility at Thomas Jefferson National Laboratory~(\cite{GlueX:2019mkq}). The GlueX experiment studies photoproduction between a 9 GeV linearly polarized beam of photons and a proton target. The photon beam is produced through coherent bremsstrahlung from electron beam interactions with a diamond radiator~(\cite{GlueX:2020idb}). The energy of the photon beam can vary with the radiator's position, with the maximum photon beam energy equal to the electron beam energy. For more information on the GlueX (Gluon-Excitation) experiment, please see Ref.~\cite{GlueX:2020idb}.

The GlueX experiment can explore the $W_{\gamma p}$ energy region just below the $J/\psi$ photoproduction cross section obtained at HERA. Looking again at Figure~\ref{fig:hera}, the H1 data points (solid circles) begin at approximately $W_{\gamma p}>40$~GeV. The fixed target measurements (open triangles) extend down to just above 10 GeV. The trend at higher $W_{\gamma p}$ appears consistent down to the lower fixed-target measurements. However, 
\clearpage
\noindent it is not clear the $J/\psi$ photoproduction dependence on low $W_{\gamma p}$ from Figure~\ref{fig:hera}. In Figure~\ref{fig:gluex}, the $J/\psi$ photoproduction cross section measurements (solid black circles) are shown for center-of-mass energies of $W_{\gamma p}$ $<$ 12 GeV. There is a clear 
falling trend that can be seen in the data moving towards lower and lower $W_{\gamma p}$, approaching the threshold energy of 8.2 GeV needed to produce a $J/\psi$ meson through photoproduction~(\cite{osti_841811}).   The measurements from GlueX at lower $W_{\gamma p}$ approach the higher $W_{\gamma p}$ fixed target measurements by SLAC.

\begin{wrapfigure}{l}{0.0\linewidth}
  {
\includegraphics[width=0.5\linewidth]{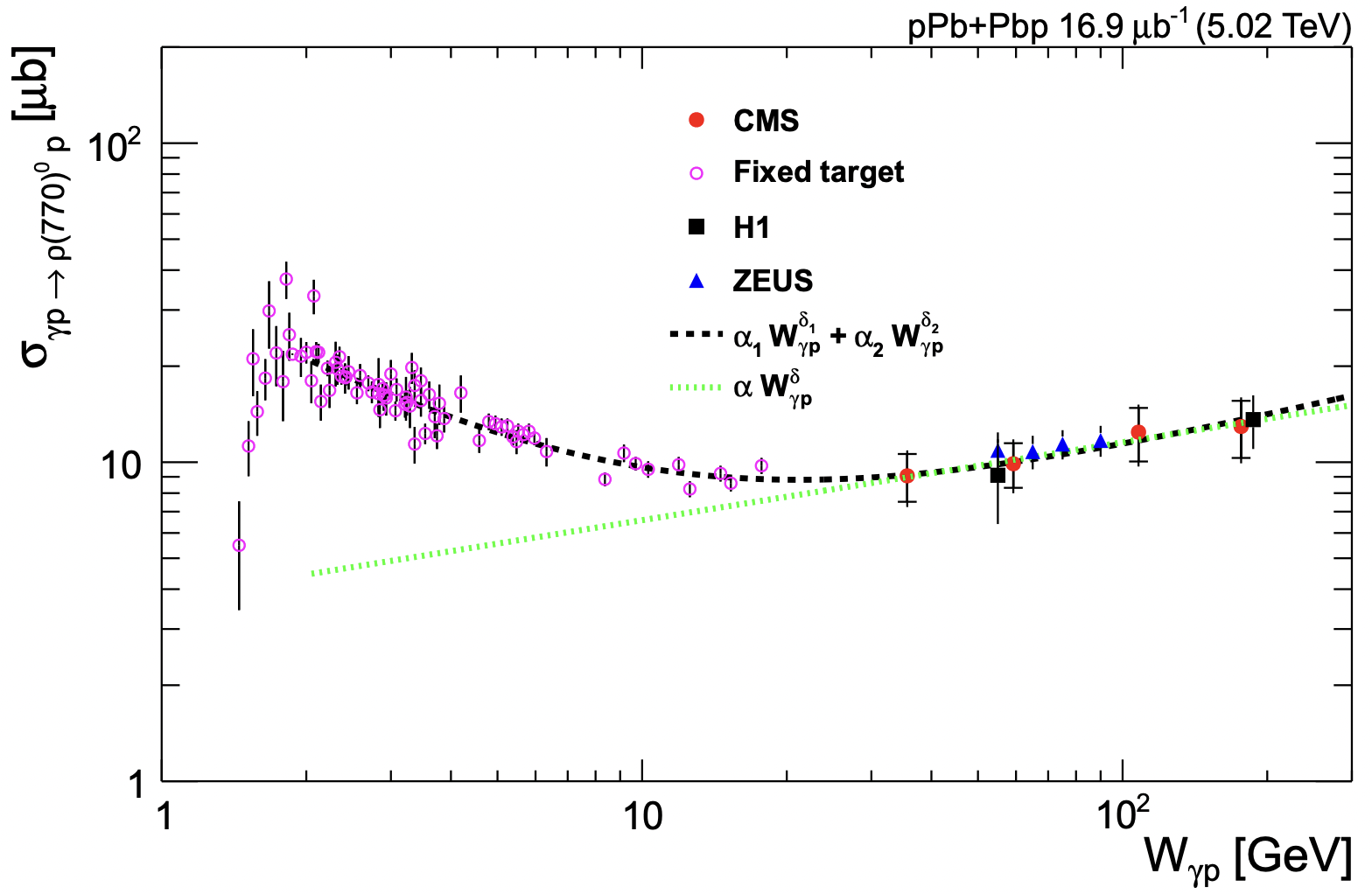}
}
  \caption{\label{fig:cms_rho} Measurement of the $\rho(770)^0$ photoproduction cross section in $p$$+$Pb collisions at $\sqrt{s_{_{NN}}}$=5.02~TeV by the CMS Collaboration (red circles) and compared with previous H1~(\cite{H1:1996prv}), ZEUS~(\cite{ZEUS:1997rof}), and fixed-target data~(\cite{E665:1997qph, Cassel:1981sx, CLAS:2004cri, CLAS:2008rpm}).  Reprinted with permission from Springer~(\cite{CMS:2019awk}).\\\\}
  {
    \includegraphics[width=1.0\linewidth]{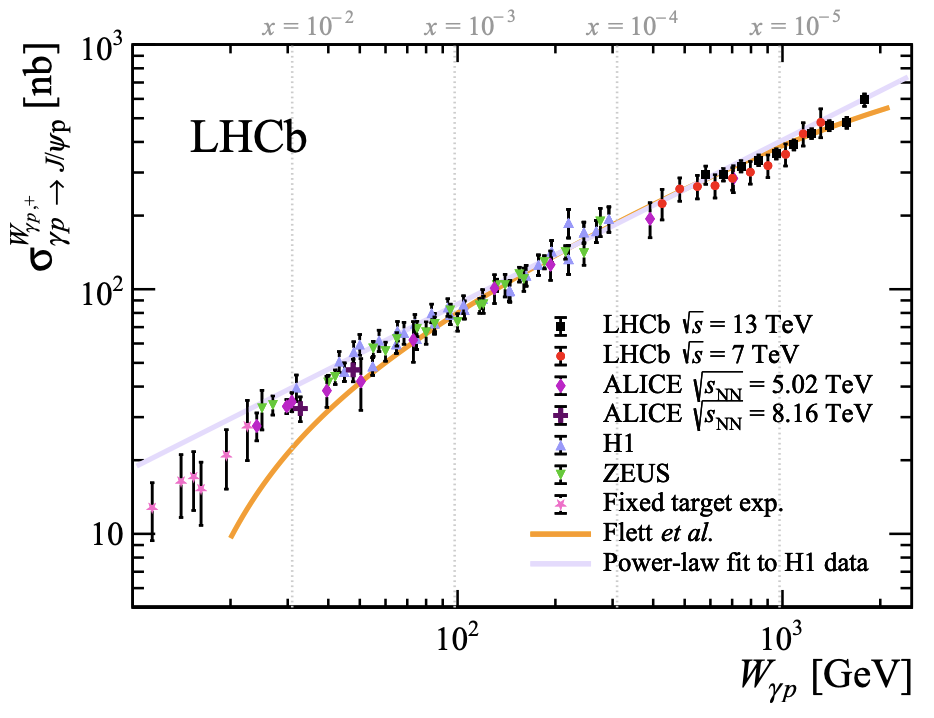}
    }
    \caption{\label{fig:lhcb_kopp}  The $J/\psi$ photoproduction cross section as a function of $W_{\gamma p}$ in $p+p$ collisions at $\sqrt{s}$=13 TeV (black squares) is compared with different models~(\cite{Flett:2020duk, H1:2013okq}).  Please see the text for the partial list of sources.  Reprinted with permission from SciPost~(\cite{LHCb:2024pcz}).}
\end{wrapfigure}

Moving to LHC energies, the CMS Collaboration measured the photoproduction cross section for $\rho(770)^0$ in $p$+Pb collisions at $\sqrt{s_{_{NN}}}$=5.02~TeV, as shown in Figure~\ref{fig:cms_rho}.  The measurements include those shown in the previous H1 plot, Figure~\ref{fig:hera}: the ZEUS data points (blue triangles), the fixed-target data points (magenta open circles), and the H1 data points (black squares).  The measurements were recorded at three different particle accelerators (SLAC, HERA, and LHC) with different beam species and collision energies. Nevertheless, the measurements are highly consistent.  The fixed-target data approaches the H1, ZEUS, and CMS data at a total center-of-mass energy between $10-20$ GeV, where the HERA and LHC measurements are comparable despite the different collision energies and beam species.  The results suggest that in $e+p$ and Pb$+p$ interactions, the electron and Pb ion act as the source of the photons~(\cite{CMS:2019awk}).  Similarly, this would imply that the proton acts as the source of the pomerons.  Since the proton beam energies at HERA and the LHC are quite different, the results suggest that the photoproduction cross section is governed by the Bjorken-$x$ of the proton, as discussed in more detail below.

The LHCb Collaboration has also performed photoproduction measurements of vector mesons and made comparisons with the previous HERA results, as shown in Figure~\ref{fig:lhcb_kopp}.  The $J/\psi$ photoproduction cross section as a function of $W_{\gamma p}$ is measured in $p+p$ collisions at $\sqrt{s}$=13 TeV (black squares)~(\cite{LHCb:2024pcz}).  The previous results from H1 and ZEUS are included, as well as the fixed-target measurements.  The LHCb Collaboration performed a similar analysis at $\sqrt{s}$=7 TeV (red circles)~(\cite{LHCb:2014acg}).  The ALICE Collaboration measured the $J/\psi$ photoproduction cross section in $p+$Pb collisions, also with Run 1 (magenta circles) and Run 2 (black rectangles) data at $\sqrt{s_{_{NN}}}$=5.02~TeV~(\cite{ALICE:2014eof,ALICE:2018oyo}) and $\sqrt{s_{_{NN}}}$=8.16~TeV~(\cite{ALICE:2023mfc}). 

The ALICE measurements at $\sqrt{s_{_{NN}}}$=5.02~TeV were published around 2014, and precede the CMS results previously discussed of $\rho(770)^0$ meson photoproduction, published around 2019.  The CMS results support the measurements from the ALICE Collaboration of $J/\psi$ photoproduction in $p+$Pb collisions, where the magenta data points in Figure~\ref{fig:lhcb_kopp} are consistent with the green data points from the ZEUS Collaboration~(\cite{ZEUS:2002wfj}).  Therefore, the $J/\psi$ photoproduction cross section in $p+$Pb collisions is consistent with the $J/\psi$ photoproduction cross section in $e+p$ collisions, supporting the conclusion the Bjorken-$x$ of the proton governs the interaction.  The CMS measurements then showed a similar behavior for a different vector meson, the $\rho(770^0$, suggesting a universal trend for vector meson photoproduction.

Returning to the LHCb results, the $W_{\gamma p}$ of the measurement is provided along the lower x-axis, while the corresponding Bjorken-$x$ is provided along the upper axis of the figure.  The collective measurements from the different experimental collaborations converge to a trend well described by a power law, as shown by the lavender fit, for values of $W_{\gamma p}$ above roughly 20~GeV.  This trend appears to hold through the highest center-or-mass energy.  The increasing cross section with increasing $W_{\gamma p}$ is attributed to the pomeron interaction, and the power-law fit assumes the H1 parameter values for the pomeron trajectory~(\cite{LHCb:2024pcz}). As previously described with the CMS $\rho(770^0)$ measurements, consistent results for the vector meson photoproduction cross section among different beam species and energies imply that the Bjorken-$x$ of the proton governs the interaction.  The simplest form of a pomeron is a bound system of two gluons, and moving toward smaller and smaller Bjorken-$x$ values implies a larger gluon density (see Figure~\ref{fig:x_scale}).  Smaller Bjorken-$x$ values increase the probability of photoproduction as the interaction can probe the deeper gluon distributions within the proton.

\subsection{Photoproduction in Peripheral Heavy-Ion Collisions }
\begin{wrapfigure}{r}{0.0\linewidth}
  {
\includegraphics[width=0.5\linewidth]{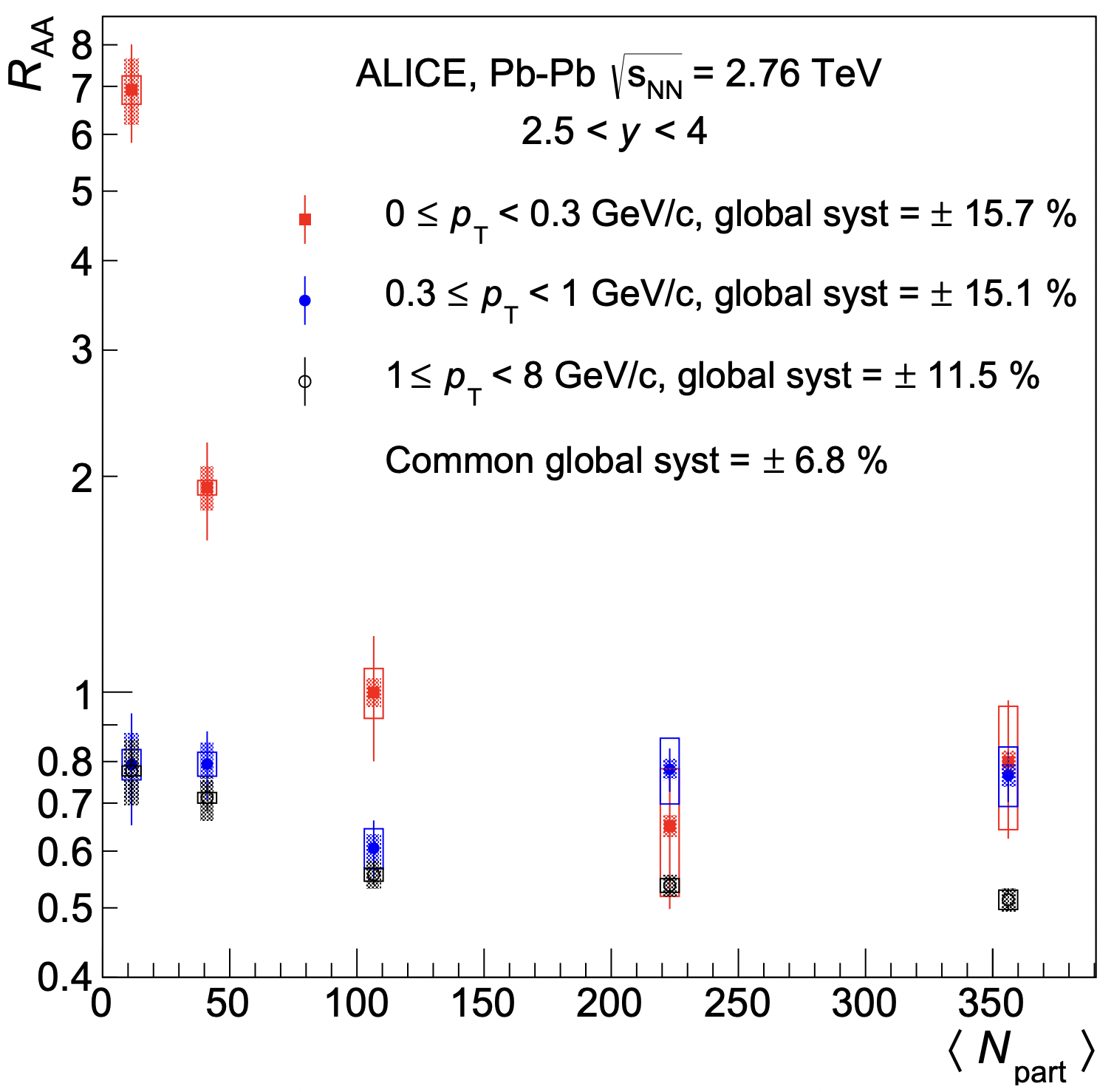}
}
  \caption{\label{fig:alice_raa} The $J/\psi$ nuclear modification factor $R_{AA}$ in Pb$+$Pb collisions at $\sqrt{s_{_{NN}}}=2.76$~TeV is shown as a function of $\langle N_{\mathrm{part}} \rangle$ for three $p_{T}$ ranges, measured by the ALICE Collaboration.  Reprinted with permission from the American Physical Society~(\cite{ALICE:2015mzu}). \\}
  {
\includegraphics[width=1.00\linewidth]{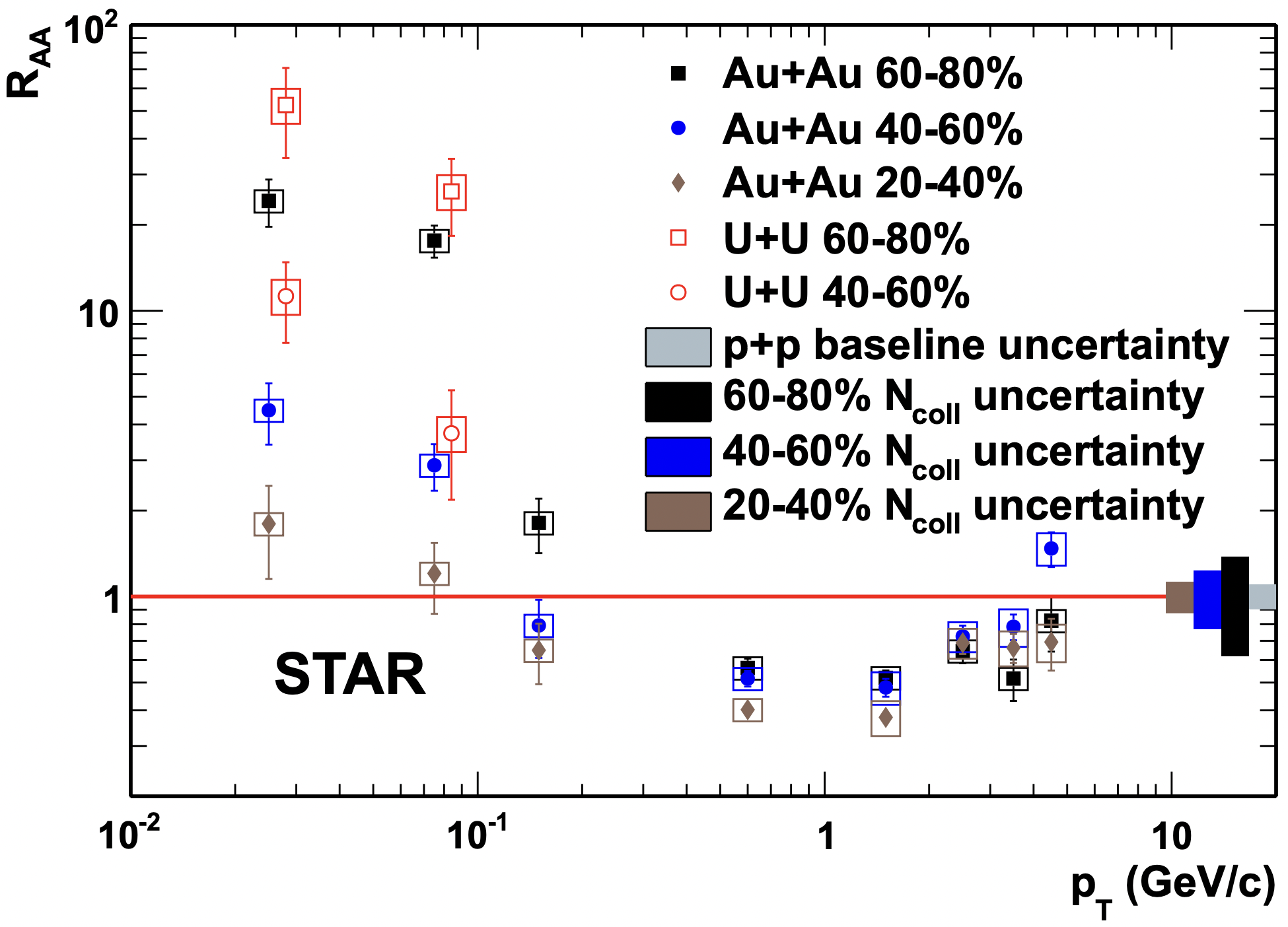}
}
  \caption{\label{fig:star_raa} The $J/\psi$ nuclear modification factor $R_{AA}$ in A$+$A collisions at $\sqrt{s_{_{NN}}}=200$~GeV shown as a function of $p_{T}$ for various collision systems and centrality classes, measured by the STAR experiment.  Reprinted with permission from the American Physical Society~(\cite{STAR:2019yox}).}
\end{wrapfigure}
In heavy-ion A$+$A collisions, the impact parameter $b$ of the collisions cannot be determined experimentally. Instead, the centrality of a collision is used to represent the impact parameter (see Section~\ref{sec:centrality}). Heavy-ion collisions can then be discussed in terms of central and peripheral collisions, generally corresponding to head-on and glancing collisions, respectively. The centrality is characterized by the percentage class of charged particles produced ($20-40$\%, for example), and also by the average number of nucleons participating in the collision, denoted $\langle N_{\mathrm{part}} \rangle$.   

An excess $J/\psi$ yield in peripheral PbPb collisions was measured by the ALICE experiment in 2016~(\cite{ALICE:2015mzu}), as shown by the red data points in Figure~\ref{fig:alice_raa}. The nuclear modification factor $R_{AA}$ shown on the y-axis is a measure of the corrected particle yield in A$+$A collisions compared to the same measurement in $p+p$ collisions. If the $R_{AA}$ is unity, then no net difference was measured between the two collision systems. The red, blue, and black data points represent three different $p_T$ ranges:   $0-300$ \mev, $300-1000$ \mev, and then greater than 1 GeV/$c$, where the measurements at the lowest $p_T$ range show the largest values. The measurements also increase with decreasing $\langle N_{\mathrm{part}} \rangle$, indicating that the $J/\psi$ yield in A$+$A collisions is increasing compared to $p+p$ collisions as the collisions become more peripheral. ALICE postulated the results could be due to photoproduction occurring in peripheral collisions~(\cite{ALICE:2015mzu}), since Monte Carlo simulation models expect coherent photoproduction to occur for $J/\psi$ candidates with $p_T < 300$~MeV/$c$~(\cite{Klein:2016yzr}).

The STAR experiment performed a similar measurement of the $J/\psi$ nuclear modification factor in Au$+$Au collisions at $\sqrt{s_{_{NN}}}=200$~GeV in 2019~(\cite{STAR:2019yox}). In Figure~\ref{fig:star_raa}, the $J/\psi$ $R_{AA}$ is shown as a function of $p_T$ for several different centrality classes and collision systems and includes the $p+p$ baseline uncertainty~(\cite{Zha:2015eca}). The $R_{AA}$ is generally seen below unity at larger values of $p_T$, and increasing with decreasing transverse momentum. The various centrality classes correspond to mid-range (brown, blue, red circle data points) or peripheral (black, red square data points) collisions. The STAR results confirm the earlier ALICE results, where the $J/\psi$ yield in peripheral A$+$A collisions is seen to increase for the lowest $p_T$ values. Here, STAR shows that the enhancement in the nuclear modification factor occurs for $J/\psi$ candidates with $p_T < 100$ \mev.   

\begin{figure}[t]
  \begin{subfigure}[b]{0.45\textwidth}
    \includegraphics[height=0.7\textwidth]{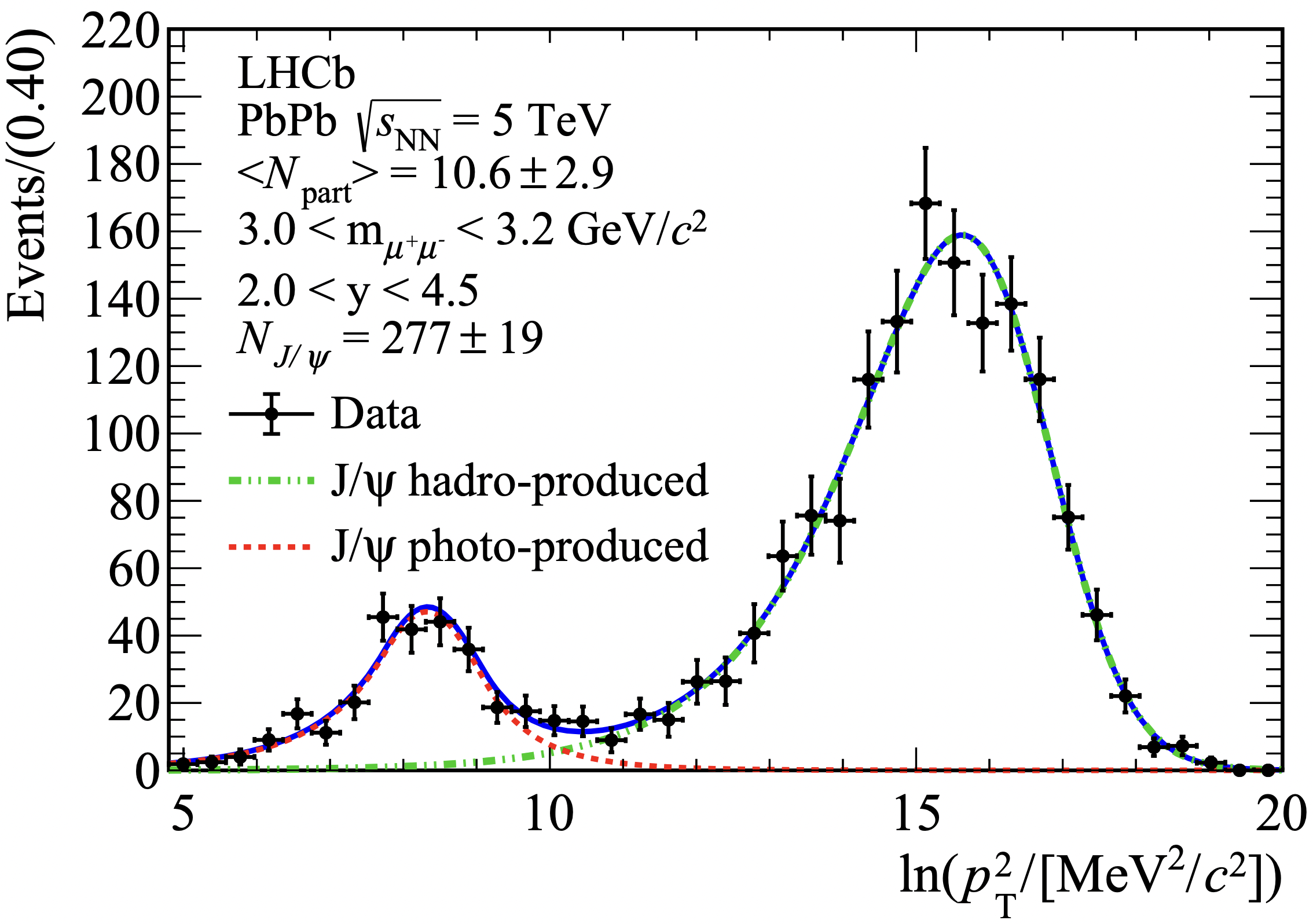}
  \end{subfigure}
 \hfill
  \begin{subfigure}[b]{0.45\textwidth}
    \includegraphics[height=0.7\textwidth]{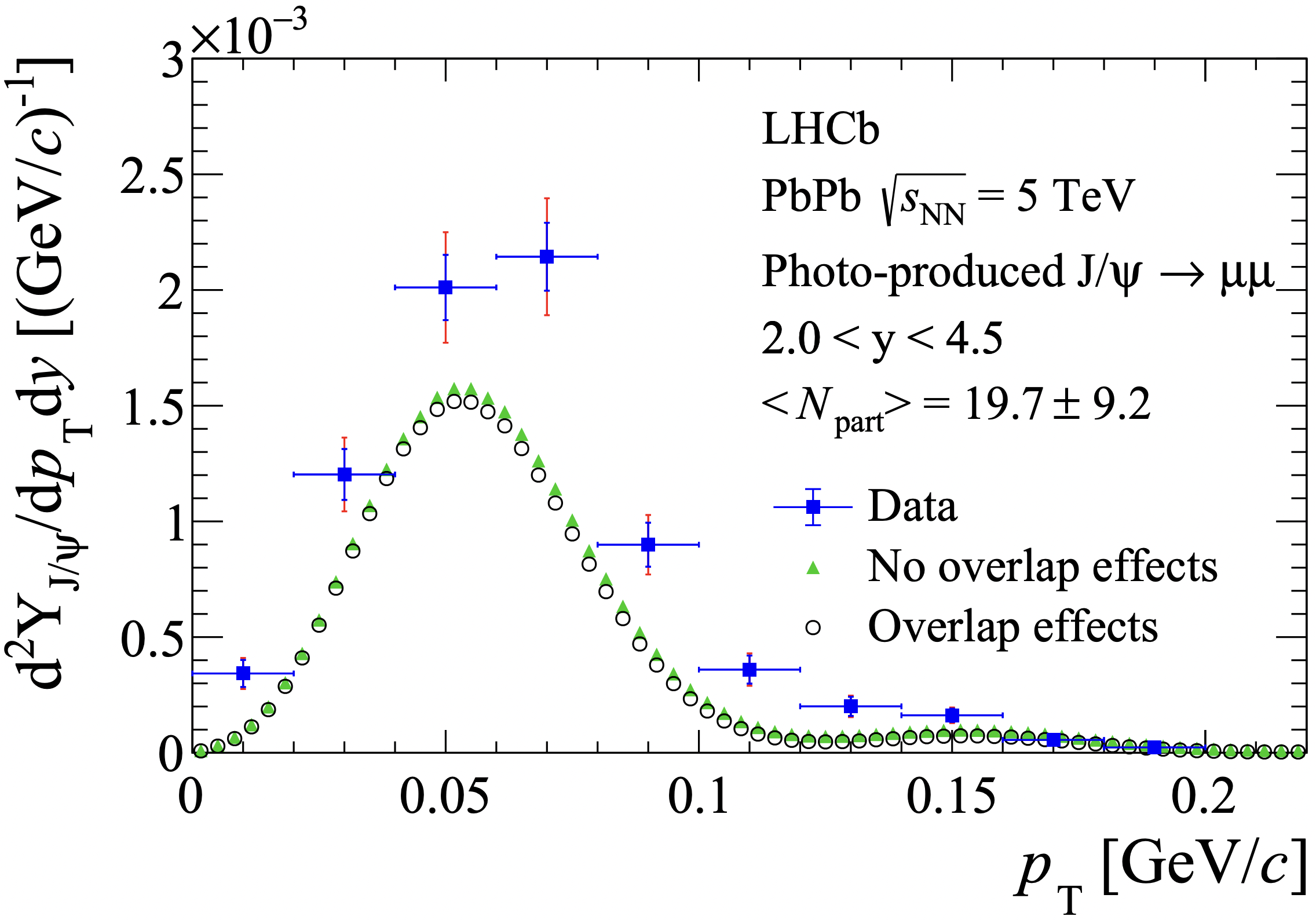}
     \end{subfigure}
  \caption{\label{fig:lhcb_belin} Left: The distribution of $J/\psi$ events as a function of the logarithm of $(p_T)^2$ in peripheral Pb$+$Pb collisions, measured by the LHCb experiment.  Two distinct peaks can clearly be seen, where the peak at the lower logarithm of $(p_T)^2$ represents the contribution from photoproduction.  Right:  The $J/\psi$ differential yield representative of photo-produced events shown as a function of $p_T$. Reprinted with permission from the American Physical Society~(\cite{LHCb:2021hoq}).}
\end{figure}

The LHCb experiment also investigated potential photoproduction in peripheral Pb$+$Pb collisions at $\sqrt{s_{_{NN}}}=5$~TeV~(\cite{LHCb:2021hoq}). Figure~\ref{fig:lhcb_belin} shows the distribution of $J/\psi$ events as a function of the logarithm of $(p_T)^2$ in the plot on the left. Two distinct peaks can be seen, where the peak at the lower logarithm of $(p_T)^2$ represents the contribution to $J/\psi$ events from photoproduction, while the peak at the
\clearpage
\noindent larger logarithm of $(p_T)^2$ represents the contribution to the $J/\psi$ events from hadronic (non-diffractive) interactions. In the plot on the right of Figure~\ref{fig:lhcb_belin}, the $J/\psi$ differential yield representative of photo-produced events is shown as a function of $p_T$. LHCb determined that the mean $p_T$ of these $J/\psi$ candidates is approximately 65~\mev, consistent with coherent $J/\psi$ photoproduction, and confirming both the ALICE and STAR results.

\subsection{Exotic Candidates}
\begin{wrapfigure}{r}{0.0\linewidth}  
  {
\includegraphics[width=0.5\linewidth]{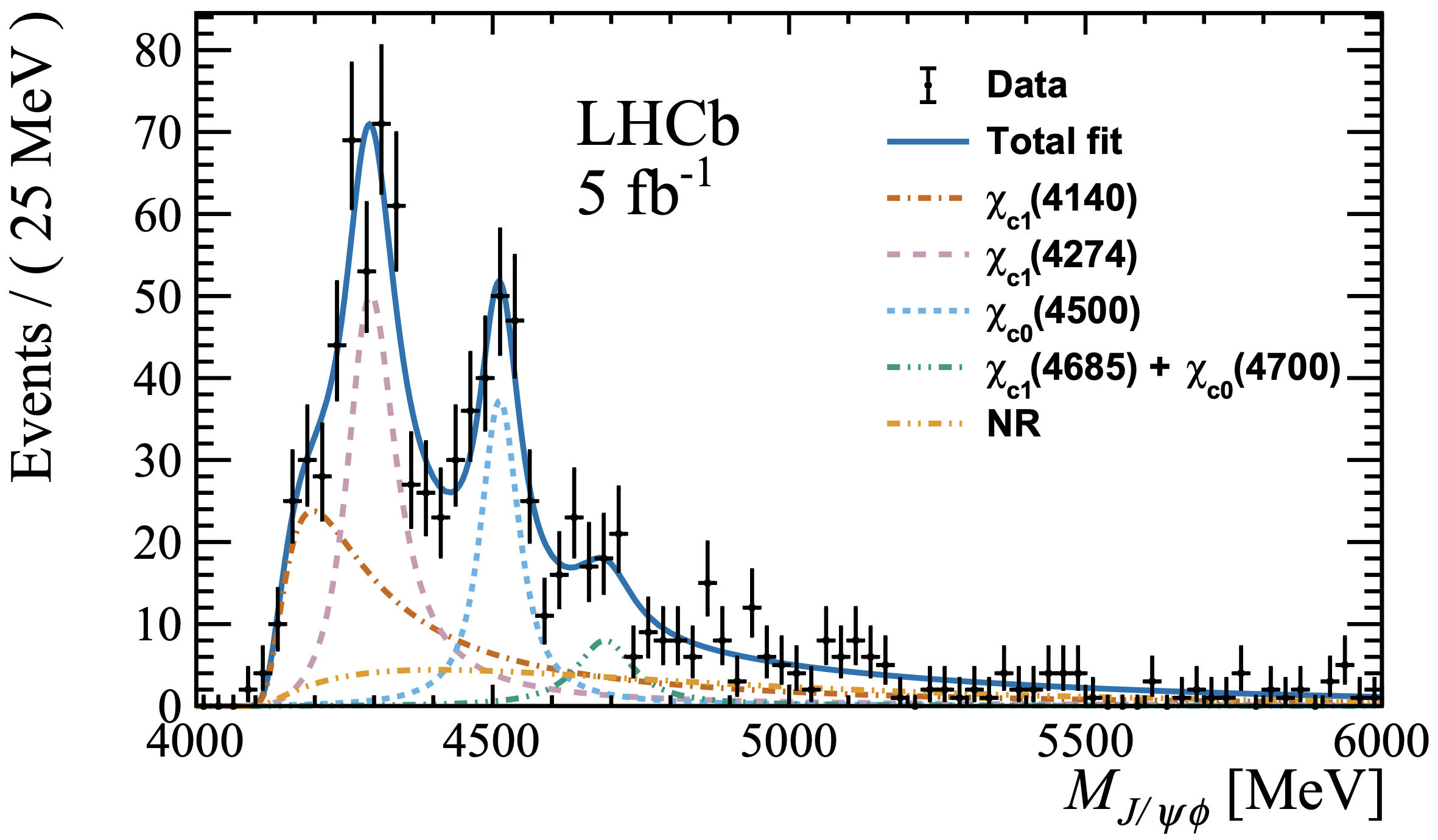}
}
  \caption{\label{fig:lhcb_jpsiphi} LHCb measurement of $\chi_{c_1}(4140)$, $\chi_{c_1}(4274)$, $\chi_{c_0}(4500)$, $\chi_{c_1}(4685)$, and $\chi_{c_0}(4500)$ in centrally produced events where $\sim$70\% of the data sample is estimated to come from dissociative interactions.  Reprinted with permission from the American Physical Society~(\cite{LHCb:2024smc}). }
\end{wrapfigure}

The CDF experiment at Fermi National Accelerator Laboratory first measured the $J/\psi\phi$ spectrum from $B^+\rightarrow J/\psi \phi K^{+}$ decays in $\sqrt{s} =1.96$ TeV $p+\bar{p}$ collisions and found evidence for a near threshold structure around 4100~MeV/$c^2$ with a significance of 3.8$\sigma$~(\cite{CDF:2009jgo}). Later, the LHCb experiment published an analysis in 2012 that did not find evidence for the $X(4140)$ in $p+p$ collisions at $\sqrt{s}=7$ TeV, and disagreed by 2.4$\sigma$ with the CDF results~(\cite{LHCb:2012wyi}). The spectrum was also studied by the D0 collaboration in 2014 with the same collision energy and species as the CDF data, where the $X(4140)$ signal peak was confirmed with $3.1\sigma$ significance~(\cite{D0:2013jvp}). The CMS collaboration then announced the observation of a peaking structure in excess of  5$\sigma$ significance in $p+p$ collisions at $\sqrt{s}=7$~TeV with measured mass and width consistent with the CDF results~(\cite{CMS:2013jru}).

In 2017, using the larger Run 2 data sample, the LHCb collaboration measured four signal peaks from an amplitude analysis of $B^+\rightarrow J/\psi \phi K^{+}$, each with significance of at least $5\sigma$~(\cite{LHCb:2016axx}). The amplitude analysis required that the ``observed $m_{\phi K}$ and $m_{J/\psi\phi}$ masses are analyzed simultaneously with the distributions of decay angles''~(\cite{LHCb:2016axx}). Using this new analysis approach, LHCb determined that the structures in the $J/\psi\phi$ spectrum correspond to $\chi_{c_1}(4140)$, $\chi_{c_1}(4274)$, $\chi_{c_0}(4500)$, and $\chi_{c_0}(4700)$, where all structures are consistent with exotic states.  For more information on LHCb particle naming conventions, see Ref. (\cite{Gershon:2022xnn}).  

Most recently, an LHCb analysis in $p+p$ collisions at $\sqrt{s}=13$~TeV was performed in 2025 to study the $J/\psi \phi$ invariant mass spectrum in diffractive interactions~(\cite{LHCb:2024smc}), as shown in Figure~\ref{fig:lhcb_jpsiphi}.   The data sample was collected during Run 2 and is estimated to contain approximately 70\% dissociative interactions, a contribution determined using information from the HeRSCheL detector~(\cite{Akiba:2018neu}).  The same three lower invariant mass structures were measured in the spectrum as in the non-diffractive analysis~(\cite{LHCb:2016axx}) previously discussed, while the fourth structure could not be resolved independently, such that $\chi_{c_0}(4700)$ was instead measured as $\chi_{c_{0}}(4700)$ plus $\chi_{c_{1}}(4685)$.  

The $J/\psi\phi$ invariant mass spectrum is composed of a $c\bar{c}$ pair contribution from the $J/\psi$ meson and a $s\bar{s}$ pair contribution from the $\phi$ meson, and therefore the peaking structures observed in the spectrum are tetraquark candidates. Since tetraquarks cannot be classified within the conventional scheme of baryons and mesons, they are considered exotic particles. However, it is also possible that the peaking structure could be molecular states or a hybrid mix of states, which would also be considered exotic candidates. In addition to these possibilities, a re-scattering effect could potentially explain the structures as well~(\cite{LHCb:2016axx}).

\section{Conclusion}
\label{sec:conclusion}

One of the key takeaways in the study of high-energy nuclear physics is the consistency. The Quark Model was proposed, in which the proton was described as having internal structure, and experiments at SLAC confirmed that the proton is indeed a composite particle. Pomerons were proposed to explain the increase in the total cross section with increasing energy, and HERA experiments confirmed that diffractive measurements are consistent with the pomeron trajectory. The $J/\psi$ photoproduction cross section for the photo-nucleus system $W_{\gamma-p}$ was measured at HERA and confirmed by GlueX at CEBAF as well as by LHCb, CMS, and ALICE experiments at the LHC. The $J/\psi$ nuclear modification factor $R_{AA}$ was measured in peripheral collisions by ALICE at the LHC, and confirmed by STAR at RHIC. LHCb also measured the mean transverse momentum of the $J/\psi$ candidates and found they were consistent with coherent photoproduction. Additionally, the four tetraquark candidates measured by LHCb in hadronic collisions was confirmed by a later LHCb analysis of the same invariant mass spectrum in diffractive events.  

Across different collider energies, beam species, experiments, and measurement techniques, physics results are consistently confirmed and verified in high-energy nuclear physics. Particle accelerators have provided a wealth of information regarding the physics of the strong and electroweak interactions. They will continue to do so with the upcoming Electron-Ion Collider at Brookhaven National Laboratory and the Future Circular Collider at the European Organization for Nuclear Research.  As discussed in earlier sections of this article, the strong nuclear force was discovered only about 100 years ago. There is still very much to learn about this fundamental force that governs all visible matter in the Universe.
\section{Future Colliders}
\label{sec:future}
The field of high-energy nuclear physics has reached an exciting time in history. As described in the first few chapters, the world's first high-energy particle accelerators were designed and built at Brookhaven National Laboratory and the European Organization for Nuclear Research within just a few years of each other. The two laboratories also share a similar mission in the peaceful study of nuclear research. and have remained on the cutting edge of science for decades since their founding. High-energy nuclear physics research will continue to explore new ground with the anticipated construction of two new colliders at BNL and CERN.   

\subsection{Electron-Ion Collider}
RHIC, the largest and most powerful particle accelerator built at BNL, operated its last particle collisions in early 2026 after 25 years of running.  The physics mission of RHIC, which began in 2000, was to discover and characterize the quark-gluon plasma through the study of Au$+$Au heavy-ion collisions.  By 2008, discussions of building the Electron-Ion Collider were underway at major international conferences~(\cite{Aidala:2008ic}), and the physics arguments and objectives were formalized in the EIC White Paper published in 2012~(\cite{Accardi:2012qut}).  The main physics mission of the EIC is the study of the gluon through deep-inelastic scattering measurements over a range of collision energies (approximately $20-140$~GeV).  The Electron-Ion Collider will occupy the same infrastructure as RHIC, but will require the installation of a new electron beam facility.  The EIC will have the capability to run beams of electrons, protons, light ions, and heavy ions~(\cite{Yano:2025cmt}).  The Electron-Ion Collider received CD-3B approval by the Department of Energy Critical Decision funding timeline in February 2026 (105), which permits the project to begin initial construction.  

As of March 2026, the ePIC collaboration has been established as the primary experimental group at the EIC with scientists from over 170 institutions in 24 countries.  Formal studies exploring a second EIC detector have been carried out by scientists at Brookhaven~(\cite{Kim:2026ytt}) and other institutions~(\cite{Nadel-Turonski:2024irq}), with workshops also being held at the Center for Frontiers in Nuclear Science at Stony Brook University~(\cite{cfns_1,cfns_2}).  
First collisions at the EIC are expected in 2034, with the first physics collisions expected in 2035-2036.  

\subsection{Future Circular Collider}
The Future Circular Collider has been endorsed by the international physics community as the successor to the Large Hadron Collider, following the recommendation of the European Strategy for Particle Physics in 2020. Plans to build the FCC have been discussed since as early as 2014~(\cite{Koratzinos:2014cla}). The FCC approval process includes a Member State decision scheduled for 2028, during which a final decision on the project is expected. If the FCC is approved by the Member States, plans for construction could begin in the early 2030s. For the FCC feasibility report published in 2025, numerous configurations of a new tunnel were investigated. The FCC is projected to have a total circumference of 90 km, compared to the current LHC circumference of 26 km, requiring new tunnel excavation. The optimal current model location for the new FCC tunnel would overlap the LHC tunnel at Point 8 and extend into new territory, including passing under or possibly through Lake Geneva. 

The proposed physics program would include two distinct stages, which would require different infrastructure:  $e+e$ beams are proposed for the first 15-year period of FCC data-taking, beginning in the 2040s. A long shutdown period would follow, during which the FCC tunnel would undergo a significant upgrade, which has been compared to the LHC upgrade from the Lepton Electron Collider. The second phase of construction would run hadron-hadron beams, including proton as well as heavy-ion beams. The FCC aims to reach a first-ever 100 TeV collision energy for $p+p$ collisions.  Including initial construction of the tunnel, the FCC timeline would define the CERN physics program into the next century. To read more about the physics goals of the $e+e$ and $h+h$ programs at the FCC, see ~(\cite{FCC:2018evy}) and (\cite{FCC:2018vvp}), respectively. 

\section{Further Reading} 
\label{sec:reading}
Many topics were introduced in this article but only briefly discussed.  Please see the following references for further reading: \\
$\bullet$ First known particle detector design:  \\
\indent \textit{Particle accelerators in the XXI century}, by M. Vretenar (\cite{Vretenar:2024yme}) \\
$\bullet$ Collider physics and operations: \\
\indent \textit{Ion Colliders}, by W. Fischer ~(\cite{Fischer:2013brf}) \\
$\bullet$ Elementary particles: \\
\indent \textit{Introduction to Elementary Particles}, by D. Griffiths ~(\cite{Griffiths:2008zz}) \\
$\bullet$ Kinematics of inelastic scattering: \\
\indent \textit{An Introduction to Quantum Field Theory} by M. Peskin, \textit{et. al.} ~(\cite{Peskin:1995ev}) \\
$\bullet$  Regge Theory:  \\
\indent \textit{Pomeron as Quark-Gluon Strings and Multiple Hadron Production at SPS Collider Energies}, by A.B. Kaidalov, \textit{et. al.}  ~(\cite{Kaidalov:1982xe}) \\
$\bullet$ Current theoretical model with pomerons: \\
\indent \textit{EPOS LHC: Test of collective hadronization with data measured at the CERN Large Hadron Collider}, by T. Pierog, \textit{et. al.} ~(\cite{Pierog:2013ria}) \\
$\bullet$ $F_2$ structure function and parton distribution functions: \\ 
\indent \textit{Modern Particle Physics}, by M. Thompson ~(\cite{thomson2013modern}) \\
$\bullet$ Diffractive physics at HERA:  \\
\indent \textit{Diffractive vector meson production at HERA: From soft to hard QCD}, by I.P. Ivanov, \textit{et. al.} ~(\cite{Ivanov:2004ax}) \\ 
$\bullet$ Physics objectives for the EIC: \\
\indent \textit{Electron Ion Collider: The Next QCD Frontier : Understanding the glue that binds us all}, by  A. Accardi, \textit{et. al.}~(\cite{Accardi:2012qut}) \\
$\bullet$ Physics objectives for the FCC-ee: \\
\indent \textit{FCC-ee: The Lepton Collider : Future Circular Collider Conceptual Design Report Volume 2}, by the FCC Collaboration ~(\cite{FCC:2018evy}) \\
$\bullet$ Physics objectives for the FCC-hh: \\
\indent \textit{FCC-hh: The Hadron Collider : Future Circular Collider Conceptual Design Report Volume 3}, by the FCC Collaboration ~(\cite{FCC:2018vvp})  

\section{List of Relevant Websites} 
\label{sec:websites}

''BNL''  \url{https://www.bnl.gov/}\\
``BNL Newsroom'' \url{https://www.bnl.gov/newsroom/}\\
``Britannica'' \url{https://www.britannica.com/}\\
``CERN'' \url{https://home.cern/}\\
``CERN Courier'' \url{https://cerncourier.com/}\\
``EBSCO'' \url{https://www.ebsco.com/}\\
``GSI Theory Department'' \url{https://theory.gsi.de/~ebratkov/}\\
``LLNL'' \url{https://www.llnl.gov/}\\
``LBNL'' \url{https://www.lbl.gov/}\\
``Science Museum Group'' \url{https://collection.sciencemuseumgroup.org.uk} \\
``The Nobel Prize Organisation'' \url{https://www.nobelprize.org/}\\
''University of Chicago Explainers" \url{https://news.uchicago.edu/explainers}
\begin{ack}[Acknowledgments]\\
    All figures in this article have been previously published, and the authors wish to thank all original authors for their work.  The authors would also like to thank Pawel Nadel-Toronski and Michael Winn for helpful suggestions, and Guest Editor Raju Venugopalan for the opportunity to contribute this article to the \textit{Encyclopedia of Nuclear Physics}.  
\end{ack}

\seealso{DIS at small-$x$ HERA overview}, by Amanda Cooper-Sarkar \\ \textit{Encyclopedia of Nuclear Physics: Hadron Structure and High Energy QCD}
\seealso{Ultra-peripheral collisions at RHIC and LHC}, by Spencer Klein and Guillermo Contreras Nuno\\ \textit{Encyclopedia of Nuclear Physics: Hadron Structure and High Energy QCD}
\bibliographystyle{elsarticle-harv} 
\bibliography{reference_v2}

\end{document}